\documentclass[preprint,12pt]{elsarticle}
\usepackage{amsmath,amssymb}
\usepackage{graphicx}
\usepackage{booktabs}
\usepackage{xcolor}
\usepackage{enumitem}
\definecolor{fsolid}{HTML}{005B96}
\definecolor{finter}{HTML}{C1440E}
\definecolor{fadvec}{HTML}{00795E}
\definecolor{fdisp}{HTML}{B8860B}

\usepackage{siunitx}
\usepackage{xurl}
\usepackage{hyperref}

\journal{Annals of Nuclear Energy}

\begin{document}

\begin{frontmatter}

\title{A transient thermal-hydraulics module for
pebble-bed HTGR cores}

\author[sutd]{Seow Chun Yong\corref{cor}}
\ead{chunyong_seow@mymail.sutd.edu.sg}
\author[snrsi]{Tan Zhe Chuan}
\author[snrsi]{Xiao Sicong}
\author[sutd]{Ricky Ang}
\cortext[cor]{Corresponding author}
\address[sutd]{Singapore University of Technology and Design, 8 Somapah Road,
Singapore 487372, Singapore}
\address[snrsi]{Singapore Nuclear Research and Safety Institute, National University
of Singapore, 16 Prince George's Park, Singapore 118415, Singapore}

\begin{abstract}
Digital twins of advanced nuclear reactors require computationally efficient
physics-based models that predict transient behaviour, and appropriate
datasets for training surrogate models. However, transient thermal-hydraulics
datasets for pebble-bed high-temperature gas-cooled reactors (HTGRs) remain
limited. This study presents a thermal-hydraulics solver for the steady-state
and transient thermal behaviour of pebble-bed HTGR cores in normal operation.
The model uses a two-dimensional axisymmetric porous-medium formulation with
separate energy equations for the solid and the helium coolant, and includes
thermal non-equilibrium, interphase heat transfer, radial dispersion and
temperature-dependent material properties. An effective thermal conductivity
of the bed is used to account for contact conduction, gas conduction and
radiation, without fitted parameters. Transient heat conduction inside the
fuel pebbles is represented by an eigenfunction expansion that gives the fuel,
moderator and pebble-centre temperatures. Further models describe coolant flow
through channels in the side reflector, nuclear heating of the side reflector,
and heat transfer to the reactor cavity.
Against the SANA-1 experiments, the root-mean-square (RMS) error of the
temperatures is 23.7 K in the 30 kW test and 36.9 K in the 10 kW test. For the
HTR-MODUL-200, the solid temperature differs from that of the HTR Code Package
by 8.3 K RMS over the bed. For HTR-10, the RMS error at 11 thermocouples at
full power is 30.2 K, against 23.6 K for PANTHERMIX at the same points. The
solver provides a basis for coupling to a neutronics code and for generating
transient datasets for surrogate models designed for digital twins.
\end{abstract}


\end{frontmatter}

\section{Introduction}\label{sec:intro}

Digital twins are receiving considerable attention in nuclear
power~\cite{kochunas2021dtuq}, and much of this attention is directed at
advanced reactor designs~\cite{doe2020gemina,lim2026genivdt}. A digital
twin is a virtual representation of a physical plant that is updated with
plant data to remain concurrent with the plant's state, and that serves a
defined purpose in its operating lifecycle~\cite{yadav2021dtgaps}. It can infer
quantities that are not measured, such as the temperature fields inside the
core, and it can evaluate control actions before they are
executed~\cite{kochunas2021dtuq,yadav2021dtgaps}.
Real-time simulation of high-fidelity physics-based models has been
identified as one of the key challenges for digital
twins~\cite{yadav2021dtgaps}. Surrogate models trained on the output of
physics-based solvers are being researched to run faster than traditional
numerical solvers without sacrificing accuracy or the quantification of
uncertainty~\cite{gong2022digitaltwin,kobayashi2024deeponet,lim2025fhr,almukhametov2026gnode}.

Most published nuclear surrogate models are trained on steady-state solutions,
or on scalar quantities extracted from a set of sampled
cases~\cite{che2022fuelperf,prince2024pebble,kobayashi2024deeponet}. Digital
twins can be designed to predict the transient behaviour of the plant under
time-dependent inputs, and would thus benefit from being trained on transient
data~\cite{lim2025fhr,almukhametov2026gnode}.

Shared datasets for training surrogate models in nuclear applications are
few. CTF4Nuclear is a common benchmark for scientific machine learning. It provides datasets from a molten salt fast reactor, a heat-pipe
microreactor, fusion magnetohydrodynamics, a TRIGA research reactor and a
natural-circulation loop~\cite{riva2026ctf4nuclear}. None of these datasets
describes a high-temperature gas-cooled reactor (HTGR), although HTGRs have
begun to enter commercial operation~\cite{jiang2026htrpmccs}, with
the HTR-PM pebble-bed plant in China operating commercially since December
2023~\cite{zhang2024htrpmloc}.

Codes with a thermal-hydraulics model of the core have been developed for
pebble-bed reactors since the AVR experimental reactor in
Germany~\cite{zhang2024hcp}, and Table~\ref{tab:codes} lists those in use.
TINTE and MGT-3D were developed at Forschungszentrum J\"ulich and RWTH Aachen.
TINTE has been used in the design and licensing of HTGRs, and MGT-3D, its
improved version, is part of the HTR Code
Package (HCP)~\cite{kasselmann2014hcp,kasselmann2018hcp,zhang2024hcp}. DAYU is
the thermal-hydraulics code of the Institute of Nuclear and New Energy
Technology (INET) of Tsinghua University, for the design and accident analysis
of HTGRs~\cite{zhang2026dayu3d}. Several of these codes simulate transients,
but none of them has been used to publish a transient dataset for training
surrogate models.

\begin{table}[tbp]
\centering
\caption{Codes with a thermal-hydraulics model of the core of a pebble-bed
HTGR.}
\label{tab:codes}
\footnotesize
\begin{tabular}{@{}l>{\raggedright\arraybackslash}p{0.6\textwidth}@{}}
\toprule
Code & Use \\
\midrule
TINTE~\cite{gerwin1989tinte} & Reactor dynamics \\
MGT-3D~\cite{shi2015mgt3d,druska2012tintemgt} & Reactor dynamics; successor of TINTE \\
DALTON-THERMIX~\cite{ding2009daltonavr,boer2010daltonthermix} & Coupled neutronics and thermal-hydraulics; evaluated against transients measured in the AVR and HTR-10 \\
TORT-TD/ATTICA3D~\cite{seubert2012tortattica} & Time-dependent neutron transport coupled to three-dimensional thermal-hydraulics \\
DAYU~\cite{zhang2025dayu,zhang2026dayu3d} & Thermal-hydraulic design and accident analysis of HTGRs \\
NECP-Panda~\cite{xu2026necppandath} & Three-dimensional steady-state thermal-hydraulics \\
Pronghorn~\cite{novak2019pronghorn,novak2021pronghorn} & Porous-media thermal-hydraulics, in the MOOSE framework; validated against the SANA experiments \\
\bottomrule
\end{tabular}
\end{table}

This paper presents a thermal-hydraulics solver module for pebble-bed HTGR
cores, built to generate transient datasets for core manoeuvres in the
normal-operation regime. The key features of the solver are the following.
\begin{itemize}
\item The solver module models the pebble bed as a porous medium with two
temperature fields, coupled through the heat transfer correlation of the
KTA~3102.2 standard, and represents the temperature profile inside each pebble
by relaxation modes of the heat equation in a sphere.
\item The effective conductivity of the bed follows the three-path
model~\cite{iaea2000sana}, with no fitted constant, and the module
is validated against the SANA-1 heated pebble-bed experiments.
\item Outside the bed, the module represents a coolant stream in the side
reflector, nuclear heat deposited in the side reflector, and a path for heat
from the side reflector to the reactor cavity.
\item The module reports the Richardson number for every run, which marks
where buoyancy stops being small against the forced flow and the model leaves
the normal-operation regime it is built for.
\end{itemize}

Section~\ref{sec:flow} describes the program flow of the module, from its
inputs to the steady state and the transient. Section~\ref{sec:thermal} gives
the governing equations, the closures and the simplifications of the model,
and its range of validity.
Section~\ref{sec:benchmarks} describes the input decks for SANA-1, the
HTR-MODUL-200 and HTR-10, and compares the module with the measurements of
SANA-1 and HTR-10 and with HCP on the HTR-MODUL-200.
Section~\ref{sec:conclusions} concludes. The supplementary material gives the
discretisation, the closures and the details of the input decks.

\section{Program flow}\label{sec:flow}\label{sec:plant:prescribed}

The module solves a run in two stages. It first solves the steady state, which
gives the initial state of the core, and then steps through the transient
calculation, with the power distribution supplied to it as an input at every
step.

The core is described to the module by an input deck, a set of files written
with a form editor supplied with the module and read by the module.
Table~\ref{tab:deck} lists the files. The main file of the deck is given to
the module on the command line and names the other files. The power density
$q'''$ is read from an HDF5 or a CSV file, either as a spatial shape
multiplied by the total power at each time or as the full field at each time. The helium mass flow $\dot m$
and the helium inlet temperature $T_{\mathrm{in}}$ are tables in time.

\begin{table}[tbp]
\centering
\caption{Files of an input deck.}
\label{tab:deck}
\footnotesize
\begin{tabular}{@{}p{\dimexpr 0.21\textwidth-0.84\tabcolsep\relax}p{\dimexpr 0.10\textwidth-0.4\tabcolsep\relax}>{\raggedright\arraybackslash}p{\dimexpr 0.69\textwidth-2.76\tabcolsep\relax}@{}}
\toprule
File & Format & Contents \\
\midrule
\texttt{deck.json} & JSON & Main file: the names of the other files; the start time, end time and time step of the run; the condition at the outer face \\
\texttt{core.json} & JSON & Zones in $r$ and $z$, each a pebble bed, a solid or a gas, with its material, and the porosity of the bed; radial bands of the side reflector; dimensions of the pebble and, optionally, the share of pebbles that hold fuel; rated thermal power \\
\texttt{materials.json} & JSON & Materials, each defined once by name: density, emissivity, and the graphite grade, which fixes the correlation for the conductivity, with the parameters of that correlation and the elastic constants of the pebble graphite, or a constant conductivity \\
\texttt{thermal.json} & JSON & The model for the conductivity of the bed; optionally, the fast neutron dose, the nuclear heating of the reflector and the heat path to the reactor cavity (Table~\ref{tab:deck_optional}) \\
\texttt{mesh.json} & JSON & Number of cells between consecutive boundaries of the zones \\
\texttt{fluid.json} & JSON & Helium pressure, nominal mass flow of the helium circuit and nominal inlet temperature; the flow paths of the circuit, each with its share of the circuit mass flow; the mass flow, as a fraction of the nominal, and the inlet temperature, as tables in time \\
Power & HDF5 or CSV & Power density in every cell of the bed, as a shape and the total power in time as a fraction of the rated power, or as the full field in time \\
\bottomrule
\end{tabular}
\end{table}

The deck may also optionally give the features of the plant outside the bed,
listed in Table~\ref{tab:deck_optional}.

\begin{table}[tbp]
\centering
\caption{Optional entries of the input deck for the features of the plant
outside the bed. The radial bands are given in \texttt{core.json}, the
coolant streams in \texttt{fluid.json}, and the other entries in
\texttt{thermal.json}.}
\label{tab:deck_optional}
\footnotesize
\begin{tabular}{@{}>{\raggedright\arraybackslash}p{\dimexpr 0.25\textwidth-\tabcolsep\relax}>{\raggedright\arraybackslash}p{\dimexpr 0.75\textwidth-\tabcolsep\relax}@{}}
\toprule
Optional input parameters & Description \\
\midrule
Radial bands of the side reflector & Inner and outer radius of each band, dividing the side reflector into concentric rings (Default: the side reflector is a single region) \\
Fast neutron dose & Fast neutron dose of the graphite in each band, which may extend through the top and bottom reflectors, and in each solid zone; it selects the irradiated or the unirradiated conductivity (Default: unirradiated conductivity throughout) \\
Nuclear heating of the side reflector & Share of the total power deposited in each band, which is taken from the bed (Default: all the nuclear heat is deposited in the bed) \\
Coolant streams in the side reflector & One or more streams, each a set of bored channels, given by the band or the radius that holds them, the diameter of the channels and either their number or the share of the band they occupy, with its direction of flow and its share of the circuit mass flow (Default: no helium flows through the side reflector) \\
Heat path to the reactor cavity & The layers between the side reflector and the cavity cooler, from the inside out. Each is a solid layer, given by its radii and conductivity, or a gas gap, given by its radii and either its radiative exchange factor or the emissivities of its faces. The temperature of the cooler, and optionally a convection coefficient at the cooler. (Default: the outer face of the side reflector is adiabatic) \\
\bottomrule
\end{tabular}
\end{table}

The module outputs a set of HDF5 files for the solid, fluid, fuel,
moderator and pebble centre temperatures of the core across the timeframe set in the input
files, and a report that gives the Richardson number and the energy balance
of the core at every time. Because the power is read from a file, the module
can be run with a prescribed power, and by taking a given set of power
distributions and returning the fuel and moderator temperature fields, it
provides a practical interface for coupling with neutronics calculations. In
this paper, the power is prescribed in every test, so that the
tests measure the thermal-hydraulics alone.

\begin{figure}[tbp]
\centering
\includegraphics[width=\textwidth]{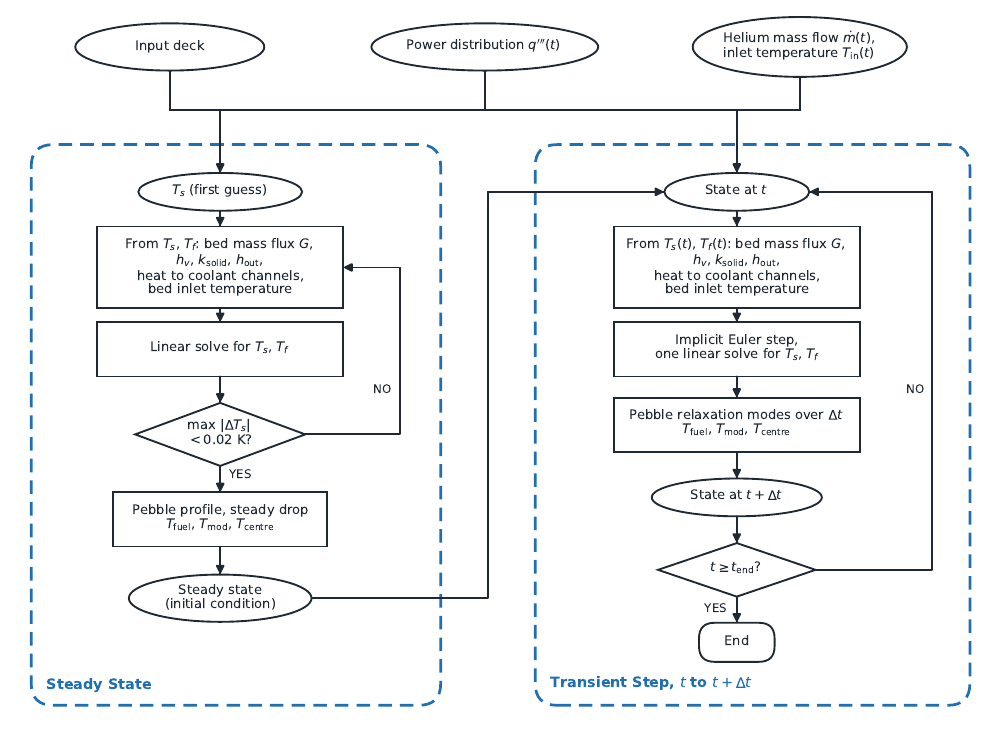}
\caption{Calculation flow of the thermal-hydraulics module. The steady state
is the initial condition of the transient.}
\label{fig:th_flow}
\end{figure}

Figure~\ref{fig:th_flow} shows the two stages. The steady state is solved at
the inputs at the start of the run, and the transient advances from it in
steps of length $\Delta t$ until the end of the run.

In the steady state, the mass flux of the helium is first solved from the
momentum balance of the bed at the current helium temperatures. The energy
equations of the solid and of the helium are then solved together as one linear
system, with the mass flux and the temperature-dependent properties held at
their current values. The mass flux and the interphase coefficient, which is
evaluated at the mean of the solid and helium temperatures, are then updated
from the new temperatures, together with the conductivities of the bed and of
the reflector graphite. So are two quantities that depend on the features of
the plant outside the bed. One is the heat that the coolant channels take from
the reflector, which sets the temperature of the helium entering the bed. The
other is the conductance of the heat path to the cavity, which depends on
temperature through radiation across its gas gaps. The system is then solved
again, and the iteration stops when the solid temperature changes by less than
\SI{0.02}{K} in every cell between iterations.

A transient step solves the same system as the steady state, except that the
heat stored in the solid and the helium is included and advanced over a step
of length $\Delta t$ by the implicit Euler method. The mass flux is solved
once at the start of the step, at the mass flow of the step and the
temperatures of the previous step, and the properties and the features outside
the bed are taken at those temperatures rather than iterated, so each step is a
single linear solve of the energy equations. The temperature
profile inside the pebbles is advanced over the same step.

\section{Thermal-hydraulics model}\label{sec:thermal}

\subsection{Governing equations}\label{sec:thermal:equations}

The core is modelled in two-dimensional axisymmetric geometry in the radial
coordinate $r$ and the axial coordinate $z$, with $z$ increasing downward from
the top of the bed, where the cold helium enters. A pebble is centimetres in
diameter, and the bed it sits in is metres across and metres tall. At the scale
of the core, the pebble bed can therefore be treated as a porous medium of
graphite and helium, in proportions set by the porosity $\varepsilon$, the
fraction of the bed volume occupied by the helium. The heat is released in the pebbles and is carried away
by the helium. The model therefore carries two temperature fields, the solid
temperature $T_s$ and the fluid temperature $T_f$, and one energy equation for
each~\cite{novak2021pronghorn}.

\paragraph{The solid}
Energy conservation in the solid reads
\begin{equation}
\begin{aligned}
\underbrace{(1-\varepsilon)\,\rho_s\,c_{p,s}(T_s)\,
\frac{\partial T_s}{\partial t}}_{\text{storage}}
={}& \underbrace{\nabla\cdot\left[k_{\mathrm{solid}}(T_s, z)\,
\nabla T_s\right]}_{\text{effective conduction}}
+ \underbrace{q'''(r, z, t)}_{\text{heat sources}} \\
&- \underbrace{h_v(G, T_s, T_f)\left(T_s - T_f\right)}_{\text{transfer
to the helium}} .
\end{aligned}
\label{eq:solid}
\end{equation}
The left-hand side is the rate at which the graphite stores heat. The factor
$1-\varepsilon$ is the share of the bed volume that is graphite, $\rho_s$ is
the density of the graphite and $c_{p,s}$ its specific heat, which rises with
temperature~\cite{butland1973graphitecp}. Graphite stores a great deal of heat
for its volume, and this term is the reason the core responds slowly to a
change of power or flow. The term is zero in the steady state, where the
temperatures do not change in time.

The first term on the right-hand side carries heat through the bed by
conduction. Heat crosses a pebble bed by three mechanisms, each in series
with conduction through the pebbles themselves. In each, $k_p$ is the
conductivity of the pebble graphite. For the reactors it is from the correlation of
Table~2.9 of~\cite{iaea2013tecdoc1694} in temperature and in the fast neutron
dose of the graphite, with the dose set by the input deck; for the SANA-1
pebbles it is the correlation given with that
benchmark (Section~S3.1). The quantity $k_f$
is the conductivity of the helium~\cite{kta3102p1}.
\begin{itemize}
\item Conduction from pebble to pebble through the small areas where
neighbouring pebbles touch, from the model of Chan and
Tien~\cite{chan1973packed} for spheres of radius $R_p = d_p/2$ pressed together
by a load $p_c$,
\begin{equation}
\frac{k_{\mathrm{c}}}{k_p} = \frac{1}{0.531\,S}
\left[\frac{3\,(1-\mu^2)\,F_c\,R_p}{4\,E}\right]^{1/3} \frac{N_A}{N_L},
\label{eq:kcontact}
\end{equation}
\begin{equation}
F_c = \frac{p_c\,S_F}{N_A},
\label{eq:kcontact_force}
\end{equation}
where $F_c$ is the force on one contact, $\mu$ is the Poisson ratio and $E$ the
Young's modulus of the pebble graphite, $S$ and $S_F$ are shape factors of the
packing, and $N_A$ and $N_L$ are the numbers of contacts per unit area and per
unit length. The bracket is the Hertzian contact radius.
The packing is taken as simple cubic~\cite[pp.~301--302]{iaea2000sana}, for which $S = S_F = 1$, $N_A = 1/(4R_p^2)$ and $N_L = 1/(2R_p)$, the
load is the weight of the bed above the contact,
\begin{equation}
p_c = \rho_s\,(1-\varepsilon)\,g\,z,
\label{eq:kcontact_load}
\end{equation}
at a depth $z$ below the top of the bed, and the elastic constants are
$\mu = 0.136$ and $E = \SI{9.0e9}{Pa}$~\cite[p.~302]{iaea2000sana}.
\item Conduction through the helium in the gaps between the pebbles, from the
model of Zehner and Schl\"under~\cite{zehner1970},
\begin{equation}
\frac{k_{\mathrm{ZS}}}{k_f} = 1 - \sqrt{1-\varepsilon}
+ \sqrt{1-\varepsilon}\;\Phi(\kappa, B),
\label{eq:zs}
\end{equation}
\begin{equation}
\Phi = \frac{2}{N_{\mathrm{ZS}}}\left[\frac{B(\kappa-1)}{N_{\mathrm{ZS}}^2\kappa}\ln\frac{\kappa}{B}
- \frac{B+1}{2} - \frac{B-1}{N_{\mathrm{ZS}}}\right],
\label{eq:zs_phi}
\end{equation}
\begin{equation}
N_{\mathrm{ZS}} = 1 - \frac{B}{\kappa},
\qquad B = 1.25\left(\frac{1-\varepsilon}{\varepsilon}\right)^{10/9},
\label{eq:zs_b}
\end{equation}
where $k_{\mathrm{ZS}}$ is the contribution of this path to the effective
conductivity of the bed, $k_f$ is the conductivity of the helium itself,
$\kappa = k_p/k_f$, and $B$ is the shape factor of the unit cell. The
first term of Eq.~\eqref{eq:zs} is the path through the helium alone and the
second the path through the pebbles in series with the helium between them.
\item Radiation from one pebble surface to the next across the voids, from the
same cell model with radiation in place of gas conduction, as modified by
Breitbach and Barthels~\cite{breitbach1980radiant},
\begin{equation}
k_{\mathrm{rad}} = \left\{\left[1 - \sqrt{1-\varepsilon}\right]\varepsilon
+ \frac{\sqrt{1-\varepsilon}}{2/\epsilon_r - 1}\,\frac{B+1}{B}\,
\frac{1}{1 + \dfrac{1}{(2/\epsilon_r - 1)\,\Lambda}}\right\}
4\sigma T_s^3 d_p,
\label{eq:krad}
\end{equation}
\begin{equation}
\Lambda = \frac{k_p}{4\sigma T_s^3 d_p},
\label{eq:krad_lambda}
\end{equation}
where $\sigma$ is the Stefan-Boltzmann constant and $\epsilon_r$ the
emissivity of the pebble surface, taken as
0.85~\cite[Table~4.15]{iaea2013tecdoc1694}. The factor in $\Lambda$
represents conduction through the pebble in series with radiation from its
surface.
\end{itemize}
The three conductivities are combined into one effective
conductivity~\cite[pp.~301--302]{iaea2000sana},
\begin{equation}
k_{\mathrm{solid}}(T_s, z) =
k_{\mathrm{rad}}\big(T_s;\, \varepsilon, d_p, \epsilon_r\big)
+ k_{\mathrm{ZS}}\big(T_s;\, \varepsilon\big)
+ k_{\mathrm{c}}\big(T_s, z;\, \varepsilon, d_p, \mu, E\big).
\label{eq:ksolid}
\end{equation}

\label{sec:thermal:conductivity}In the reflectors, which are blocks of
graphite, $k_{\mathrm{solid}}$ is the conductivity of the graphite itself,
from the correlation for reflector graphite~\cite[App.~C, Table~C1]{banaschek1983jul1841},
\begin{equation}
k_{\mathrm{refl}}(T_s, r) = \lambda_0\big(\Gamma(r)\big)\, F(T_s),
\label{eq:krefl}
\end{equation}
where $F$ is a polynomial in temperature, $\Gamma(r)$ is the fast neutron dose
of the graphite at radius $r$, and $\lambda_0$ is a reference
conductivity, given for unirradiated and for irradiated
graphite~\cite[App.~A.2]{petersen1983jul1872}. The irradiated value is taken
where the fast neutron dose of the graphite is at least \SI{e21}{cm^{-2}}
(equivalent DIDO nickel dose), and the unirradiated value elsewhere, which is
a modelling choice. The dose
falls with distance from the bed, so the reflector conductivity varies with
radius.

The second term, $q'''$, is the heat released per unit volume. It is the sum of
three contributions. The first is the power released in the bed by fission
and by the radioactive decay of fission products. The second is the part of
that power deposited in the side reflector by neutrons and gamma rays that
escape the bed, as the neutrons slow down and are captured in the graphite and
the gamma rays are absorbed in it. The third is a sink in the side reflector,
where the cold helium rising through it cools the graphite.

\paragraph{The helium}
Energy conservation in the helium reads
\begin{equation}
\begin{aligned}
\underbrace{\varepsilon\,\rho_f\,c_{p,f}\,
\frac{\partial T_f}{\partial t}}_{\text{storage}}
+ \underbrace{G(r, t)\,c_{p,f}\,
\frac{\partial T_f}{\partial z}}_{\text{advection}}
={}& \underbrace{\frac{1}{r}\frac{\partial}{\partial r}\left[r\,
k_{f,r}(G, r)\,\frac{\partial T_f}{\partial r}\right]}_{\text{radial
dispersion}} \\
&+ \underbrace{h_v(G, T_s, T_f)\left(T_s - T_f\right)}_{\text{transfer
from the solid}} .
\end{aligned}
\label{eq:fluid}
\end{equation}
The first term is the heat stored in the helium, where $\varepsilon$ is the
share of the bed volume that is helium, $\rho_f$ the density of the helium and
$c_{p,f}$ its specific heat, which for helium is a constant~\cite[Eq.~2-3]{kta3102p1}.

The second term is advection. The helium flows down through the bed and carries
its heat with it. The mass flux $G$ is the
axial mass flow of helium per unit area of the bed. It comes from the momentum
balance, and varies over the radius as well as in time. Its integral
over the cross section of the bed is the mass flow $\dot m(t)$. The radial
mass flux of the momentum balance, at most 0.3 percent of the mean axial mass
flux, is left out of the advection term.

The third term is radial dispersion. As the helium threads its way around the
pebbles, the flow keeps splitting and merging, and this mixes the gas sideways.
In a packed bed, that mixing carries far more heat across the flow than
conduction through stagnant helium does. At the nominal mass flux it is
equivalent, with the closure below, to a conductivity of
\SI{412}{W.m^{-1}.K^{-1}}, against 0.23 to \SI{0.36}{W.m^{-1}.K^{-1}} for
stagnant helium.
It is represented as a conduction term with
an effective conductivity $k_{f,r}$, which grows with the mass flux and is
reduced near a wall, which suppresses the sideways motion of the gas. The closure is the dispersive term of
Reger et al.~\cite[Eq.~32]{reger2024nearwall}, $k_{f,r} = C_0\,G\,d_p\,c_{p,f}$
with $C_0 = 0.11$, where $d_p$ is the pebble diameter, and $C_0$ is halved within
one pebble radius of a wall~\cite[p.~10]{reger2024nearwall}. Only the
dispersive term is used, because conduction through the stagnant helium is already accounted for in
$k_{\mathrm{solid}}$.

The last term is the heat that arrives from the solid. It is the same term as in
Eq.~\eqref{eq:solid} with the opposite sign, so whatever the solid loses at the
pebble surfaces, the helium gains, and energy is conserved between the two
fields by construction.

\paragraph{The helium flow}
The mass flux of the helium is solved from the momentum balance of a porous
medium. In a pebble bed the drag of the pebbles on the gas far exceeds the
inertia of the gas and its viscous stresses, so the balance reduces to the
pressure gradient, the drag and the weight of the gas,
\begin{equation}
\nabla p = -R\big(\varepsilon, \lvert\mathbf{u}_s\rvert, \rho_f(T_f),
\mu_f(T_f)\big)\,\mathbf{u}_s + \rho_f(T_f)\,\mathbf{g},
\qquad \nabla\cdot\left(\rho_f\,\mathbf{u}_s\right) = 0,
\label{eq:momentum}
\end{equation}
where $\mathbf{u}_s$ is the superficial velocity, $\mathbf{g}$ the
acceleration of gravity, and $R$ the drag per unit volume and velocity of the
KTA~3102.3 standard~\cite{kta3102p3}, which depends on the porosity and on the
Reynolds number of the flow. The density and the viscosity are those of the
helium at its local temperature and the system pressure~\cite{kta3102p1}. The
balance is quasi-steady, because the helium crosses the bed in about a second
and settles to the flow its state imposes far faster than the temperatures
change.

The circulator fixes the total mass flow, and the helium enters the bed only at
its top and leaves only at its bottom. The model therefore writes the mass flux
through a stream function, whose values on the axis and at the edge of the bed
carry the total flow, and removes the pressure by taking the curl of
Eq.~\eqref{eq:momentum}, as the PEBBLE code does for axisymmetric pebble-bed
cores~\cite[pp.~17--18]{stroh1979pebble}. The flow through the coolant
channels in the side reflector is not part of this solve.

\paragraph{Porosity of the bed}
Most codes treat the bed as a homogeneous mixture with one
porosity~\cite[Table~9, p.~31]{gerwin2010tinte}\cite[p.~123]{trabadela2020hcp}%
\cite[p.~13]{nea2013pbmr400}. Models that resolve the looser packing next to a
wall replace the KTA correlation for heat transfer, and in some cases also
that for drag, with forms corrected for the local
porosity~\cite{auwerda2011nureth,reger2024nearwall}, because
those correlations were fitted to the average behaviour of the bed, for
porosities of 0.36 to 0.42~\cite[pp.~2, 5]{reger2024nearwall}. This model uses
a single porosity over the bed, so the KTA closures it uses stay within their
range of validity, and the bed is represented as in the HCP model it is
compared with. Resolving the near-wall porosity of a packing computed by the
discrete element method, with the corrected correlations, raises the peak
solid temperature.

\subsection{Heat sources and sinks}\label{sec:thermal:source}
The heat source of Eq.~\eqref{eq:solid} is the sum of three contributions,
\begin{equation}
\begin{aligned}
q'''(r, z, t) ={}& \underbrace{(1 - \eta_r)\,q'''_{\mathrm{in}}(r, z, t)}_{\text{in
the bed}}
+ \underbrace{\sum_j \frac{\eta_j\,P(t)}{V_j}\,\chi_j(r, z)}_{\text{in the side
reflector}} \\
&- \underbrace{s(\dot m)\left[T_s - T_{\mathrm{st}}(z, t)\right]
\chi_{\mathrm{st}}(r, z)}_{\text{coolant stream}},
\end{aligned}
\label{eq:source}
\end{equation}
where $q'''_{\mathrm{in}}$ is the power density that the input deck supplies,
$\eta_j$ is the fixed fraction of the total power $P(t)$ deposited in band $j$
of the side reflector, spread uniformly over its volume $V_j$ at the height of
the bed, and $\eta_r = \sum_j \eta_j$. The function $\chi_j$ is one in the cells of
reflector band $j$ and zero in all other cells, so the second term adds heat
only in that band. The function $\chi_{\mathrm{st}}$ does the same for the
cells that a coolant stream occupies, and the third term is repeated for each
stream that the input deck gives. The second and third contributions are
present only when the input deck gives them.

In some plants the cold helium rises through
channels in the side reflector before it enters the bed, and it cools the
graphite on its way. Codes for the whole core smear these channels into a band of the
side reflector, in which the helium and the graphite share each cell and
exchange heat through a volumetric
coefficient~\cite[pp.~87--88, 130]{gerwin2010tinte}\cite[p.~13]{zhang2026dayu3d}, and
computational fluid dynamics models resolve the channels one by
one~\cite[p.~80]{auwerda2014thesis}. This model smears the channels into one
band. In that band the graphite loses heat to the stream at the rate
$s\,(T_s - T_{\mathrm{st}})$, where $T_{\mathrm{st}}$ is the temperature of the
stream at the height of the cell and $s$ is the volumetric heat transfer
coefficient between the graphite and the stream. Each channel is a tube in
which the helium flows turbulently, so the heat transfer from its wall follows
the correlation for turbulent flow in a tube~\cite{dittus1985}, which is
also applied to the channels in the reflector of the
HTR-10~\cite[p.~35]{iaea2013tecdoc1694}. The correlation is
evaluated at the diameter of the bores, $d_b$, and multiplied by the wetted
surface of the bores per unit volume of the band, $4\phi_b/d_b$, where
$\phi_b$ is the share of the band that is void,
\begin{equation}
s = \frac{4\phi_b}{d_b}\,\frac{\mathrm{Nu}\,k_f}{d_b},
\label{eq:riser_s}
\end{equation}
\begin{equation}
\mathrm{Nu} = 0.023\,\mathrm{Re}^{0.8}\,\mathrm{Pr}^{0.4},
\qquad
\mathrm{Re} = \frac{\dot m_{\mathrm{st}}\,d_b}{\phi_b\,A_{\mathrm{st}}\,\mu_f},
\label{eq:riser_nu}
\end{equation}
with $\mu_f$ and $k_f$ the viscosity and conductivity of the helium at the
inlet temperature, $\mathrm{Pr}$ its Prandtl number, and $A_{\mathrm{st}}$ the
horizontal cross section of the band. The stream is treated
as one flow along the band, and its temperature follows from an energy balance
along the direction of flow,
\begin{equation}
\dot m_{\mathrm{st}}\,c_{p,f}\,\frac{\mathrm{d}T_{\mathrm{st}}}{\mathrm{d}\ell}
= \int_{A_{\mathrm{st}}} s\left(T_s - T_{\mathrm{st}}\right)\mathrm{d}A,
\label{eq:stream_balance}
\end{equation}
in which the heat the stream gains over a length $\mathrm{d}\ell$ is the heat
the graphite loses over the horizontal cross section $A_{\mathrm{st}}$ of the
band. The mass flow of the stream, $\dot m_{\mathrm{st}}$, is a fixed share of
the mass flow of the core, which the input deck gives with the stream. The
stream enters at the reactor inlet temperature. Streams that flow up end in
the space above the bed, and the mixed temperature at which they leave is the
inlet temperature of the bed.

The total power of the core, $P(t)$, is the integral of $q'''_{\mathrm{in}}$
over the bed. The factor $1 - \eta_r$ takes out of the bed the share that the
second contribution deposits in the side reflector, so the first two
contributions together release exactly $P(t)$.

\subsection{Solid-to-fluid heat transfer}\label{sec:thermal:hv}
The interphase coefficient is the heat transfer coefficient at the pebble
surface multiplied by the pebble surface area per unit volume of bed, $a_v$,
\begin{equation}
\begin{gathered}
h_v(G, T_s, T_f) = a_v\,
\frac{\mathrm{Nu}\big(\mathrm{Re}(G), \mathrm{Pr}(\bar T), \varepsilon\big)
\,k_f(\bar T)}{d_p}, \\
a_v = \frac{6\,(1-\varepsilon)}{d_p}, \qquad
\bar T = \frac{T_s + T_f}{2}.
\end{gathered}
\label{eq:hv}
\end{equation}
The Nusselt
number $\mathrm{Nu}$ is that of the KTA~3102.2 standard, an empirical
correlation fitted to heat transfer measurements on pebble beds over a wide
range of flows~\cite{kta3102p2}. It grows with the Reynolds number of the flow
through the bed, formed from the local mass flux, so $h_v$ follows the flow
over the bed and during a transient, and
it depends on the Prandtl number of the helium and on the porosity.

The standard specifies that the helium properties are evaluated at the mean
$\bar T$ of the pebble surface temperature and the helium
temperature~\cite[p.~2]{kta3102p2}. The porosity is uniform over the bed, so
$h_v$ varies with position through the mass flux and these temperatures.

Where the input deck declares a gas space above the bed, the helium flows into
the bed without obstruction, and the standard prescribes half the value of the
Nusselt number for the first layer of pebbles~\cite[p.~2]{kta3102p2}. The
model halves the Nusselt number over the top one pebble diameter of the bed.

\subsection{Fuel and moderator temperatures}\label{sec:thermal:pebble}
The solid temperature $T_s$ is the temperature of the pebble surface. The fuel
temperature $T_{\mathrm{fuel}}$ and the moderator temperature
$T_{\mathrm{mod}}$ are computed from $T_s$ and the local power density, through
the conduction of heat inside the pebble.

The model uses volume-averaged temperatures for the fuel and the moderator,
as the PBMR-400 benchmark, TINTE and HCP do~\cite[Table~27]{nea2013pbmr400}%
\cite[Output Block~7]{gerwin2010tinte}\cite[App.~1.4]{trabadela2020hcp}. The
fuel temperature is the average over the fuel zone of the pebble, and the
moderator temperature is the average over the whole pebble. For a pebble of this geometry, the exact
effective temperatures for the fuel and the moderator differ from these volume
averages by less than 0.2 percent~\cite[App.~B]{bende2000pebble}.

\begin{figure}[tbp]
\centering
\includegraphics[width=0.55\textwidth]{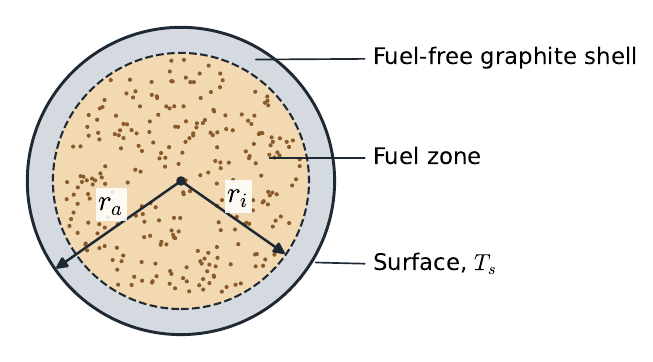}
\caption{Cross-section of a fuel pebble. The fuel zone of radius $r_i$ holds
the coated fuel particles; the fuel-free graphite shell extends to the surface
at $r_a$, where the temperature is $T_s$.}
\label{fig:pebble_schematic}
\end{figure}

A pebble has an inner fuel zone of radius $r_i$, which holds the coated fuel
particles, inside a graphite shell of outer radius
$r_a$~\cite[Sect.~4.3]{kugeler2019htr}
(Figure~\ref{fig:pebble_schematic}). With a uniform heat
source in the fuel zone, the steady drop from the centre of the pebble to its
surface is the sum of a drop across the fuel zone and a drop across the
shell~\cite[Table~4.6]{kugeler2019htr},
\begin{equation}
\begin{gathered}
\Delta T_c = \Delta T_{\mathrm{FZ}} + \Delta T_{\mathrm{S}}, \\
\Delta T_{\mathrm{FZ}} = \frac{Q}{8\pi k_{\mathrm{FE}} r_i}, \\
\Delta T_{\mathrm{S}} = \frac{Q}{4\pi k_{\mathrm{FE}}}\left(\frac{1}{r_i} - \frac{1}{r_a}\right), \\
Q = \frac{q'''}{n_{\mathrm{FE}}},
\end{gathered}
\label{eq:pebble_steady}
\end{equation}
where $Q$ is the power of one pebble, $k_{\mathrm{FE}}$ is the
conductivity of the pebble graphite, and $n_{\mathrm{FE}}$ is the number
of fuel pebbles per unit volume of bed. The conductivity $k_{\mathrm{FE}}$ is
given by the same correlation as $k_p$~\cite[Table~2.9]{iaea2013tecdoc1694},
taken in each cell at the pebble average temperature $T_{\mathrm{mod}}$ of
Eq.~\eqref{eq:pebble_averages}. In the steady state $k_{\mathrm{FE}}$ and
$T_{\mathrm{mod}}$ are solved together in each cell, and in a transient
$k_{\mathrm{FE}}$ is taken at the temperature of the previous time step.
The steady profile gives three temperatures. The maximum fuel temperature
$T_{\mathrm{max}}$ is the temperature at the centre of the pebble. The fuel and
moderator temperatures are the integrals of the profile over the fuel zone and
over the whole pebble,
\begin{equation}
\begin{gathered}
T_{\mathrm{max}} = T_s + \Delta T_c, \\
T_{\mathrm{fuel}} = T_s + \Delta T_{\mathrm{S}} + \tfrac{2}{5}\,\Delta T_{\mathrm{FZ}}, \\
T_{\mathrm{mod}} = T_s + \left(\frac{r_i}{r_a}\right)^{3}
\left(\Delta T_{\mathrm{S}} + \tfrac{2}{5}\,\Delta T_{\mathrm{FZ}}\right)
+ \frac{3\,Q}{4\pi k_{\mathrm{FE}} r_a^3}
\left[\frac{r_a^2 - r_i^2}{2} - \frac{r_a^3 - r_i^3}{3\,r_a}\right].
\end{gathered}
\label{eq:pebble_averages}
\end{equation}
In the moderator temperature, the second term is the contribution of the fuel
zone, weighted by its share of the pebble volume, and the third term is the
contribution of the shell.

In a transient, the profile does not follow the power instantly, because heat
takes time to conduct out of the pebble. TINTE resolves this lag by solving the
heat equation on a few radial shells of the pebble, either by finite
differences or by a coarse-mesh method built on the steady analytical
solution~\cite[Sect.~2.4.2.3]{gerwin2010tinte}. Garc\'{i}a-Berrocal et
al.\ write the transient profile in a heated pebble as a series of
eigenfunctions of the heat equation in a sphere, each decaying exponentially in
time, and approximate the series by a single parabolic
profile~\cite[Eqs.~5--15]{garciaberrocal2015triso}. This model keeps the
series and truncates it at its first $N = 20$ terms. With the surface
temperature held fixed, the eigenfunctions and their time constants are
\begin{equation}
\begin{gathered}
\psi_n(r) = \frac{\sin(n\pi r/r_a)}{r}, \\
\tau_n = \frac{r_a^2}{n^2\pi^2\alpha_p}, \\
\alpha_p = \frac{k_{\mathrm{FE}}}{\rho_p c_{p,p}},
\end{gathered}
\label{eq:pebble_eigen}
\end{equation}
where $\alpha_p$ is the thermal diffusivity of the pebble graphite, and
$\rho_p$ and $c_{p,p}$ are its density and specific heat. The specific heat is
given by the same correlation as that of the solid in Eq.~\eqref{eq:solid}~\cite{butland1973graphitecp}, and
it and $k_{\mathrm{FE}}$ are evaluated as described above, so the time
constants vary over the bed. In the HTR-MODUL-200 at its operating point,
$\tau_1$ ranges from \SI{12.8}{s} to \SI{15.2}{s}.
The model carries one
amplitude $u_n$ per mode, scaled so that its steady value is the centre drop
$\Delta T_c$ of Eq.~\eqref{eq:pebble_steady},
\begin{equation}
\begin{gathered}
\frac{\mathrm{d}u_n}{\mathrm{d}t} = \frac{\Delta T_c - u_n}{\tau_n}, \\
T_{\mathrm{fuel}} = T_s + \sum_{n=1}^{N} w_n^{\mathrm{fuel}}\,u_n, \\
T_{\mathrm{mod}} = T_s + \sum_{n=1}^{N} w_n^{\mathrm{mod}}\,u_n, \\
T_{\mathrm{max}} = T_s + \sum_{n=1}^{N} w_n^{\mathrm{max}}\,u_n .
\end{gathered}
\label{eq:pebble_modes}
\end{equation}
The weight $w_n^{\mathrm{fuel}}$ is the contribution of mode $n$ to the
fuel-zone average, per unit centre drop, $w_n^{\mathrm{mod}}$ is its
contribution to the pebble average, and $w_n^{\mathrm{max}}$ is its
contribution to the centre temperature. The three sets of weights are computed
once, from the expansion of the steady profile. Each set is normalised so that,
at equilibrium, Eq.~\eqref{eq:pebble_modes} gives exactly the steady values of
Eq.~\eqref{eq:pebble_averages}. The amplitudes are carried as fields over the
bed, and they start in equilibrium with the steady state.

\begin{figure}[tbp]
\centering
\includegraphics[width=\textwidth]{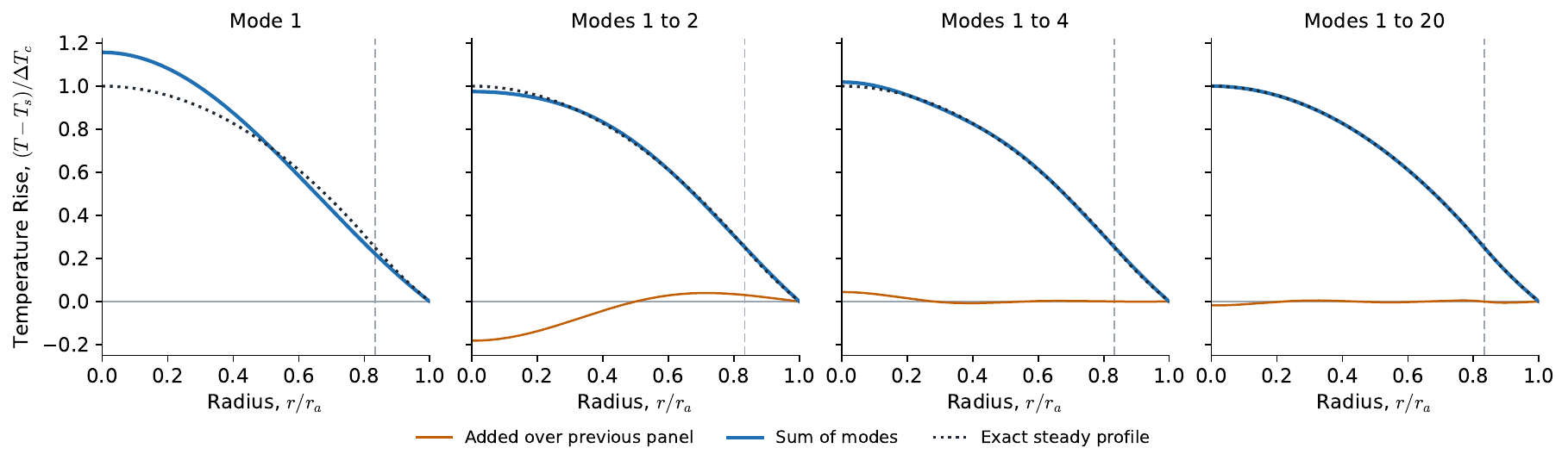}
\caption{Steady temperature rise inside a pebble above its surface, per unit
centre drop, against radius. Each panel shows the sum of the first 1, 2, 4
and 20 modes against the closed-form profile, and what that panel adds over
the previous one. The dashed vertical line is the edge of the fuel zone.}
\label{fig:pebble_mode_profile}
\end{figure}

Figure~\ref{fig:pebble_mode_profile} shows how the sum of the modes approaches
the closed-form steady profile as modes are added. Figure~S2 of the supplementary material
gives, for each number of modes, the largest difference between the response to
a step in power and the response of a 200-mode reference, over the first
\SI{60}{s}, as a fraction of the steady drop. This fraction depends on time only through
$t/\tau_n$, so it is nearly the same in every cell. At $N = 20$ it is
$1.5\times10^{-5}$ for the fuel temperature and $7.4\times10^{-6}$ for the
moderator temperature. As modes are added the first falls steadily, and the
second falls overall but not monotonically.
The error in the maximum fuel temperature oscillates with $N$, because the
steady profile changes its curvature at $r_i$, the outer edge of the fuel
zone, and each mode's value at the
centre varies as $\cos(n\pi r_i/r_a)$.

\subsection{Boundary conditions}\label{sec:thermal:plant}
\begin{figure}[tbp]
\centering
\includegraphics[width=0.85\textwidth]{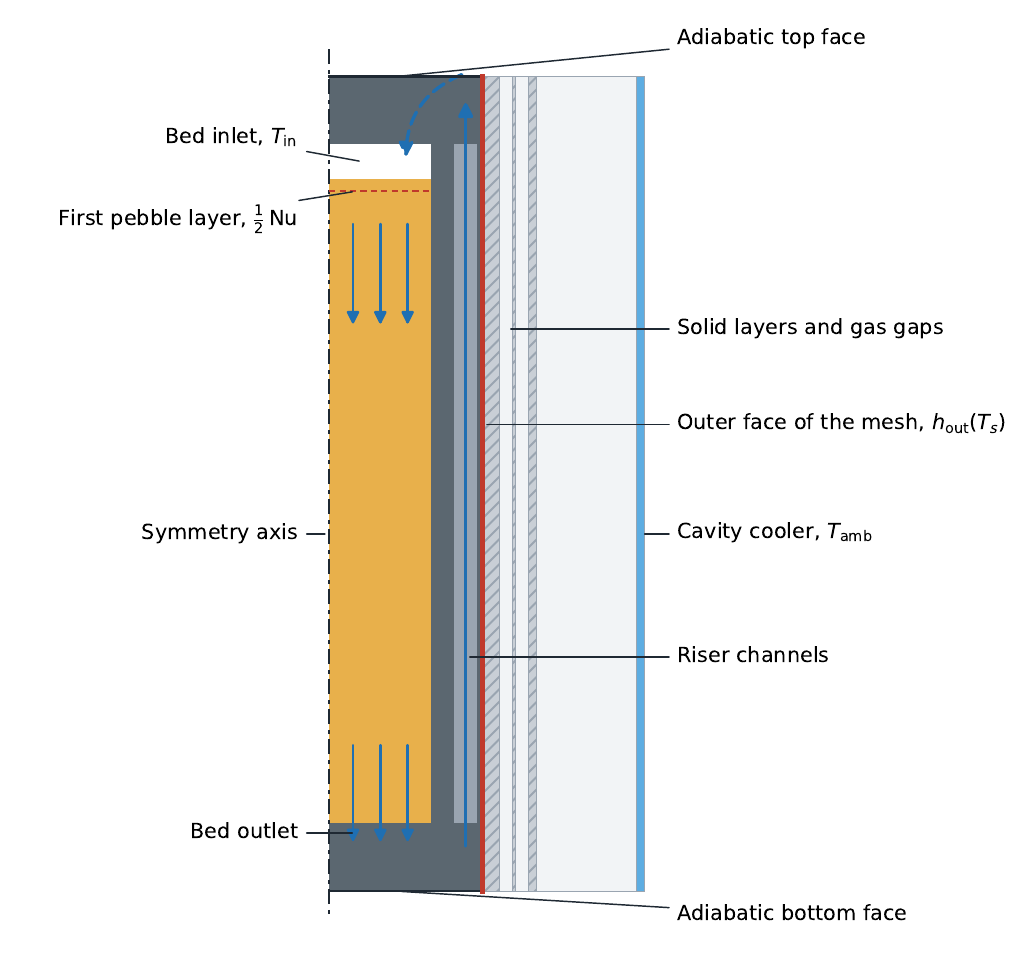}
\caption{The axisymmetric domain of the model and its thermal boundary
conditions. The red line is the outer face of the side reflector, where the
mesh ends. The layers to its right, out to the cavity cooler, are the outer
path that the input deck gives, and they enter the mesh only through
$h_{\mathrm{out}}$.}
\label{fig:thermal_boundaries}
\end{figure}

The model solves for two temperatures, that of the solid over the whole domain
and that of the helium over the bed, and each takes conditions on the edges of
its own region, illustrated in Figure~\ref{fig:thermal_boundaries}.

The solid temperature is symmetric about the axis. The top face of the top
reflector and the bottom face of the bottom reflector are adiabatic. The outer
face of the side reflector, at radius $r_o$, is where the mesh ends. Beyond it,
heat leaves through the structures around the core to the cooler of the reactor
cavity. The layers of this path are an optional input. If the input deck gives
them, the solver applies the path as a condition on the outer face,
\begin{equation}
-k_{\mathrm{refl}}\,\frac{\partial T_s}{\partial r} =
h_{\mathrm{out}}(T_s)\left(T_s - T_{\mathrm{amb}}\right) \quad \text{at } r = r_o,
\label{eq:outer_face}
\end{equation}
where $T_{\mathrm{amb}}$ is the temperature of the cooler and
$h_{\mathrm{out}}$ is the conductance of the structures outside the mesh in
series. Radiation across the gaps between them makes $h_{\mathrm{out}}$ depend on the temperature of the outer face.
The full derivation is in Section~S2.6 of the supplementary material.
The input deck may instead hold the outer face at a fixed temperature, as the
SANA-1 deck does with the measured wall temperature
(Section~\ref{sec:validation:sana}).

The helium enters the top of the bed at the temperature $T_{\mathrm{in}}$.
In plants that carry the cold helium up channels in the side reflector to the
plenum above the top reflector, the input deck gives that path as a coolant
stream. The helium enters the stream at the reactor inlet temperature
of the deck, and $T_{\mathrm{in}}$ is the mixed outlet temperature of the streams
that flow up.
For a deck without such a stream, $T_{\mathrm{in}}$ is the reactor inlet
temperature. The helium leaves the bottom
of the bed without a boundary condition, because the upwind discretisation of
the advection term takes no information from downstream. No heat is dispersed
through the helium across the edges of the bed.

\subsection{Range of validity}\label{sec:envelope}

The module is built for core manoeuvres in normal operation. Its momentum
balance carries the weight of the gas, but its energy equation advects the
helium in one direction only, so it cannot represent a flow that buoyancy
slows to a stop or reverses. For every run the module reports the Richardson
number, which compares the buoyant force with the inertial force at the scale
of a pebble,
\begin{equation}
\mathrm{Ri} = \frac{\mathrm{Gr}}{\mathrm{Re}^2}, \qquad
\mathrm{Gr} = \frac{g\,\beta\,\Delta T\,d_p^3}{\nu_f^2}, \qquad
\mathrm{Re} = \frac{G\,d_p}{\mu_f},
\label{eq:richardson}
\end{equation}
where $d_p$ is the pebble diameter, $\beta = 1/T$, $\nu_f$ and $\mu_f$ are the
kinematic and dynamic viscosity of helium, $G$ is the superficial mass flux,
and $\Delta T = P_{\mathrm{bed}}/(\dot m_{\mathrm{bed}}\,c_{p,f})$ is the rise
of the helium temperature across the bed at the current power and mass flow
of the bed. The properties of the helium are taken at the mean of the inlet
and outlet temperatures of the bed. When the flow follows the power, as in load
following, the rise stays close to its rated value and the Richardson number
grows as the inverse square of the flow. When the flow is reduced at constant
power, the rise grows as well, and the Richardson number grows faster. A
large Richardson number marks a state in which buoyancy is no longer small
against the forced flow. With no forced flow, the module solves conduction
through the bed alone, in which the helium carries no heat. When the core is
depressurised, the helium is too thin to carry much heat, and conduction and
radiation through the bed remove the heat. When the core stays pressurised
after the circulators stop, the helium circulates by natural convection and
carries heat upwards through the bed, which the module does not represent.

\section{Input decks and benchmarks}\label{sec:benchmarks}\label{sec:verification}\label{sec:validation}

Three input decks are written for the module, for SANA-1, the HTR-MODUL-200
and HTR-10, and this section compares the module with the reference of each.
In every comparison the power distribution is prescribed.

\subsection{SANA-1}\label{sec:validation:sana}
SANA-1 heated a cylindrical bed of about 9500 graphite pebbles of
\SI{60}{mm} diameter, \SI{1.5}{m} in diameter and \SI{1.0}{m} high, from a
heating element on its axis~\cite{iaea2000sana}. The comparison uses the two
stationary tests in helium, at nominal heater powers of
30 and \SI{10}{kW}, and the seven thermocouples at mid-height from the
heater to the vessel wall.

The root mean square error over the seven thermocouples
(Table~\ref{tab:sana}) is \SI{23.7}{K} in the \SI{30}{kW} test and \SI{36.9}{K}
in the \SI{10}{kW} test, against measured temperature drops across the bed of
\SI{626}{K} and \SI{320}{K}. In each test the largest error is at the
thermocouple nearest the heater, \SI{40.8}{K} at \SI{30}{kW} and \SI{66.5}{K}
at \SI{10}{kW}. The same conductivity model applied
to SANA-1 has also been found to give a computed conductivity lower than the
measured one, and the difference was attributed to natural convection of the
gas in the experiment,
which the conduction model does not
represent~\cite[p.~302]{iaea2000sana}.

\begin{table}[tbp]
\centering
\caption{The thermal model against the SANA-1 tests in helium, at mid-height,
over the seven thermocouples from the heater to the vessel wall. The error
is the computed minus the measured temperature. The drop is the measured
difference between the innermost thermocouple in the bed and the wall.}
\label{tab:sana}
\small
\begin{tabular*}{\textwidth}{@{\extracolsep{\fill}}lrrrr@{}}
\toprule
Test & Heater power & RMSE & Largest error & Drop \\
 & (kW) & (K) & (K) & (K) \\
\midrule
\SI{30}{kW} & 27.2 & 23.7 & $+40.8$ & 626 \\
\SI{10}{kW} & 8.9 & 36.9 & $+66.5$ & 320 \\
\bottomrule
\end{tabular*}
\end{table}

\subsection{HTR-MODUL-200}\label{sec:plant:modul}\label{sec:verification:hcp}
The HTR-MODUL-200 is a modular pebble-bed HTGR with a thermal rating of
\SI{200}{MW} per module, designed by
Interatom~\cite{lohnert1990htrmodule,dong2025multimodular}. Its core is a loose
bed of about 360000 fuel pebbles with a mean power density of
\SI{3}{MW.m^{-3}}~\cite{lohnert1990htrmodule}, and Table~\ref{tab:plant} lists
its nominal parameters. The deck represents the core from the axis to the outer
face of the side reflector, with the top and bottom reflectors and the gas
space above the bed, on a production mesh of 37 radial and 98 axial cells. The
solver's model of the plant takes the coolant riser, the outer heat path and
the nuclear heat deposited in the side reflector from the HCP model of the
plant~\cite{kasselmann2018hcp,hcpmodelhtrmodul200}.

\begin{table}[htbp]
\centering
\caption{Nominal HTR-MODUL-200 plant parameters~\cite{lohnert1990htrmodule,strydom2013htr,kugeler2019htr,butland1973graphitecp,kta3102p1}.}
\label{tab:plant}
\small
\begin{tabular}{@{}ll@{}}
\toprule
Quantity & Value \\
\midrule
Thermal power & \SI{200}{MW} \\
Helium mass flow & \SI{85}{kg.s^{-1}} \\
Helium inlet, outlet temperature & \SI{250}{\celsius}, \SI{700}{\celsius} \\
Helium pressure & \SI{6}{MPa} \\
Bed radius and mean height & \SI{1.5}{m}, \SI{9.43}{m} \\
Pebble diameter & \SI{0.06}{m} \\
Bed porosity & 0.39 \\
Graphite density & \SI{1740}{kg.m^{-3}} \\
Graphite specific heat & temperature dependent \\
Helium density, \SI{6}{MPa} and \SI{500}{\celsius} & \SI{3.7}{kg.m^{-3}} \\
Helium specific heat & \SI{5195}{J.kg^{-1}.K^{-1}} \\
\bottomrule
\end{tabular}
\end{table}

\begin{figure}[tbp]
\centering
\includegraphics[width=0.48\textwidth]{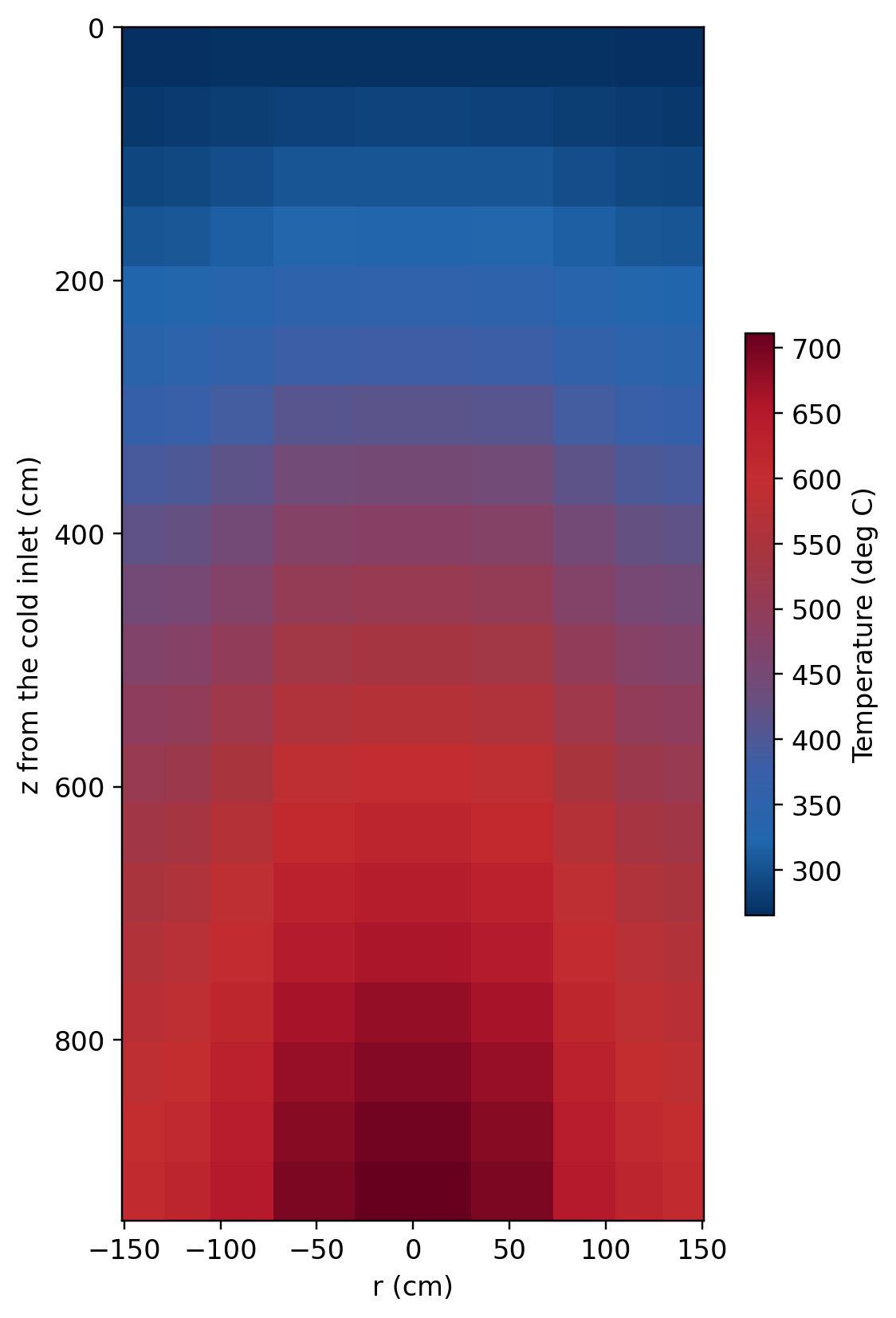}\hfill
\includegraphics[width=0.48\textwidth]{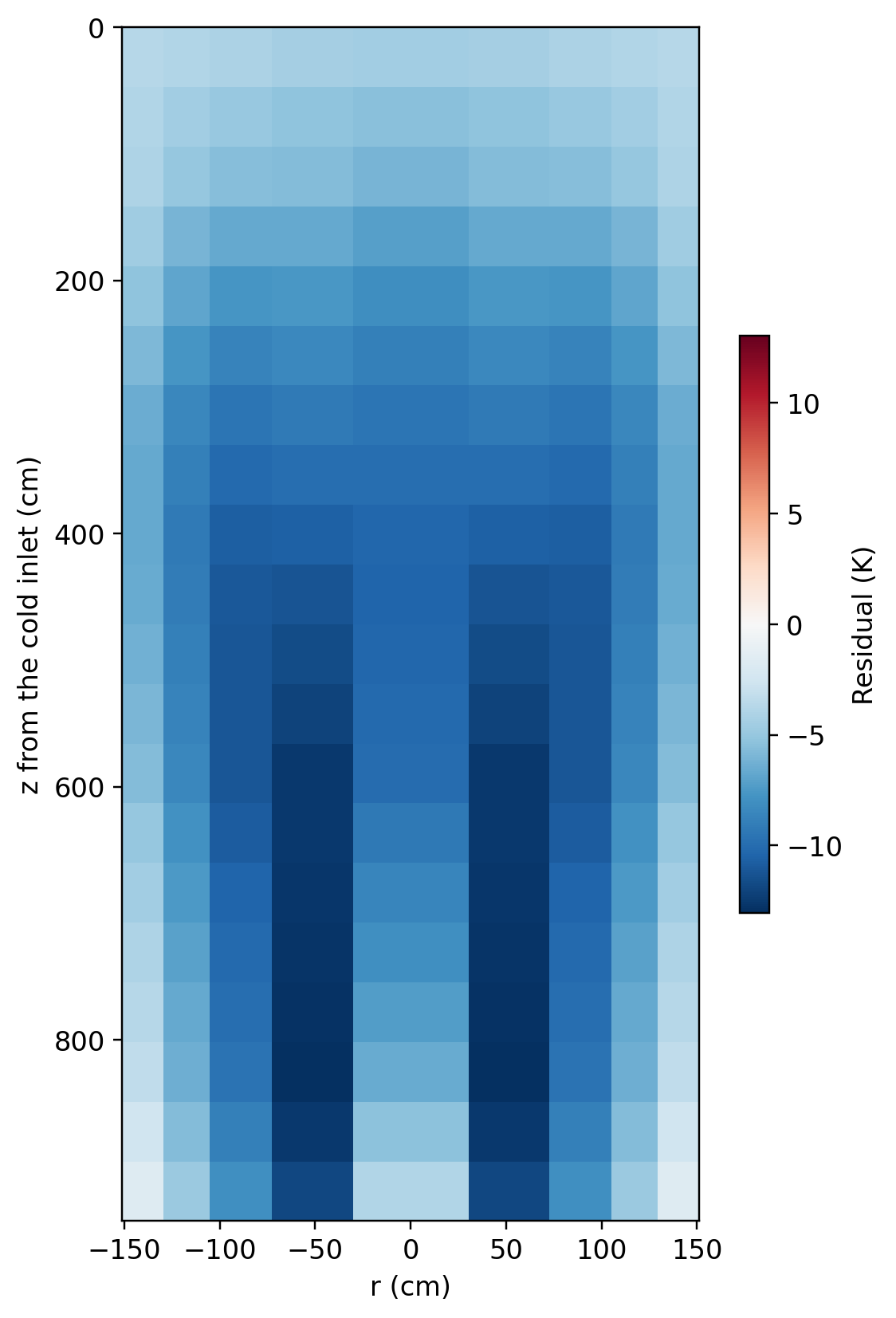}
\caption{Solid temperature of the HTR-MODUL-200 computed by the model with the
power distribution of HCP imposed (left), and its difference from the solid
temperature of HCP (right), at the cells of the HCP mesh. The cells are drawn
on both sides of the axis.}
\label{fig:hcp_field}
\end{figure}

HCP was run for the HTR-MODUL-200 at its equilibrium operating
point~\cite{kasselmann2018hcp,hcpmodelhtrmodul200}. To compare the thermal
models alone, the power distribution of the HCP solution is imposed on the
model, at the flow, inlet temperature and pressure of that solution. The power
density is taken from the HCP mesh cell by cell, so that
\SI{172.0}{MW} is released on the mesh of the model, 0.24 percent below the
\SI{172.4}{MW} of the HCP solution. The HCP solution is at a helium flow of
\SI{85.45}{kg.s^{-1}} and a hot gas temperature of \SI{638}{\celsius}, so it is
not at the nominal parameters of Table~\ref{tab:plant}.
The solid temperature of the model, which represents the pebble surface
temperature, is compared with the solid temperature of HCP at the 100 bed
cells of the HCP mesh. Table~\ref{tab:hcp} gives the results, and
Figure~\ref{fig:hcp_field} shows the solid temperature of the model and its
difference from HCP. The root mean square difference is \SI{8.3}{K}, and the
peak of the model over the 100 cells is \SI{3.9}{K} below that of HCP.

HCP also reports the temperature at the centre of the pebbles. Over the 100
cells the root mean square difference in the centre temperature is
\SI{7.9}{K}, and the peak of the model is \SI{4.8}{K} below that of HCP.
The drop from the centre of the pebble to its surface, which compares the two
pebble models directly, differs by \SI{12.7}{K} root mean square.

\begin{table}[tbp]
\centering
\caption{Temperatures of the model against HCP for the HTR-MODUL-200, with
the power distribution of HCP imposed, over the 100 bed cells of the HCP mesh.
The difference is this model minus HCP. The drop is the centre temperature
minus the surface temperature of the pebble, which in both codes is the solid
temperature.}
\label{tab:hcp}
\small
\begin{tabular}{@{}l
  S[table-format=3.1]
  S[table-format=3.1]
  S[table-format=-2.1]@{}}
\toprule
Quantity & {HCP} & {This model} & {Difference (K)} \\
\midrule
\multicolumn{4}{@{}l}{\emph{Solid temperature (\si{\celsius})}} \\
Peak & 715.3 & 711.4 & -3.9 \\
Root mean square difference & & & 8.3 \\
Largest difference in a cell & & & -13.0 \\
\multicolumn{4}{@{}l}{\emph{Pebble centre temperature (\si{\celsius})}} \\
Peak & 745.8 & 741.0 & -4.8 \\
Root mean square difference & & & 7.9 \\
\multicolumn{4}{@{}l}{\emph{Drop from pebble centre to surface (K)}} \\
At the cell of the peak centre temperature & 30.5 & 29.6 & -0.9 \\
Root mean square difference & & & 12.7 \\
\bottomrule
\end{tabular}
\end{table}

Refining the production mesh uniformly by factors of two, four and eight gives
a standard numerical uncertainty of \SI{2.4}{K}, root mean square over the
100 cells of the comparison~\cite{celik2008gci,asme2009vv20}. The root mean square difference grows
from \SI{8.3}{K} on the production mesh to \SI{10.2}{K} on the finest, so part
of the agreement on the production mesh comes from the mesh.
Halving the time step from \SI{4}{s} to \SI{2}{s}, \SI{1}{s} and
\SI{0.5}{s}, in a transient in which the power and the flow are ramped
together from 100 to 70 percent of their values at this operating point, gives
a standard numerical uncertainty of \SI{0.0009}{K} at a time step of
\SI{1}{s}, root mean square over the same 100 cells.

\subsection{HTR-10}\label{app:benchmarks}\label{app:benchmarks:htr10}\label{sec:benchmarks:htr10temp}
HTR-10 is a \SI{10}{MW} thermal test reactor that first reached criticality in
2000~\cite{iaea2013tecdoc1694}. The deck follows the benchmark
specification~\cite{iaea2013tecdoc1694,iaea2003tecdoc1382}, with two coolant
streams in the side reflector and a path for heat to the reactor cavity, and
imposes the power distribution of the specification on the
bed~\cite[Table~2.6]{iaea2013tecdoc1694}. Two inputs that the specification
does not give are modelling choices. The bypass through the clearances between
the reflector blocks is a slot of \SI{3}{mm} width, and the vessel loses heat
to the cooling panels by natural convection with a coefficient of
\SI{10}{W.m^{-2}.K^{-1}}. The deck also simplifies the specification in places:
all the reflector graphite, including the boronated carbon brick, takes one
conductivity, the empty cavity above the bed is not represented, and the
conductivities of the steel structures are constants. Section~S3.4
of the supplementary material lists these choices.

\begin{figure}[tbp]
\centering
\includegraphics[width=0.6\textwidth]{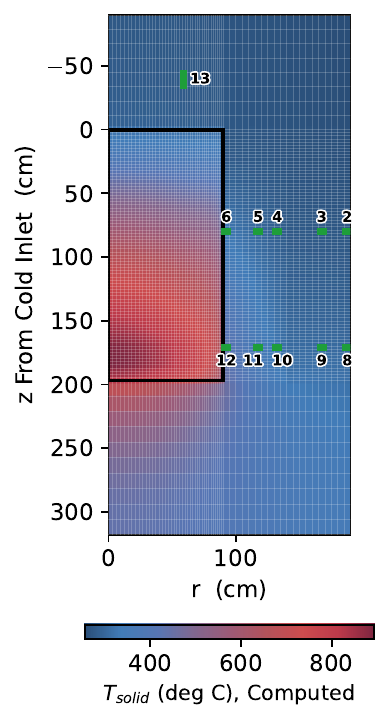}
\caption{Computed solid temperature of HTR-10 at full power, with the bed
outlined. The mesh cells of the 11 thermocouples in the side and top reflectors
are outlined in green and numbered as in Table~\ref{tab:htr10_points}.}
\label{fig:htr10_temp}
\end{figure}

At full power, 22 thermocouples recorded temperatures in the reflectors and
structures of HTR-10~\cite[Tables~2.7 and~2.27]{iaea2013tecdoc1694}, and 11 of
them lie in the side and top reflectors of the model. Over the 11 thermocouples, the root mean square
difference between the model and the measurements is \SI{30.2}{K}
(Figure~\ref{fig:htr10_temp}, Table~\ref{tab:htr10_points}). On the same
points, the PANTHERMIX code of NRG Petten differs from the measurements by
\SI{23.6}{K}~\cite[Table~2.27]{iaea2013tecdoc1694}. PANTHERMIX used a power distribution computed by its own neutronics
instead of the one supplied with the benchmark that this model
uses~\cite[p.~58]{iaea2013tecdoc1694}.

\begin{table}[tbp]
\centering
\caption{HTR-10 thermocouples in the side and top reflectors, numbered as in
Figure~\ref{fig:htr10_temp}: position, measured
temperature~\cite[Tables~2.7 and~2.27]{iaea2013tecdoc1694}, and the error of
this model and of PANTHERMIX~\cite[Table~2.27]{iaea2013tecdoc1694}. The depth
$z$ is measured from the top of the bed.}
\label{tab:htr10_points}
\small
\begin{tabular}{@{}rrrrrr@{}}
\toprule
 & & & & \multicolumn{2}{c}{Error (K)} \\
\cmidrule(l){5-6}
Point & $r$ (m) & $z$ (m) & Measured (\si{\celsius}) & This model & PANTHERMIX \\
\midrule
2 & 1.89 & 0.80 & 249.3 & $+22.3$ & $-25.1$ \\
3 & 1.67 & 0.80 & 274.3 & $+0.5$ & $+16.2$ \\
4 & 1.33 & 0.80 & 289.1 & $-2.6$ & $+25.4$ \\
5 & 1.17 & 0.80 & 313.3 & $-10.8$ & $+25.4$ \\
6 & 0.93 & 0.80 & 357.7 & $-27.2$ & $+21.4$ \\
8 & 1.89 & 1.70 & 264.8 & $+38.2$ & $-24.9$ \\
9 & 1.67 & 1.70 & 303.9 & $+2.5$ & $+10.3$ \\
10 & 1.33 & 1.70 & 328.5 & $-2.8$ & $+15.8$ \\
11 & 1.17 & 1.70 & 365.3 & $-4.6$ & $+43.7$ \\
12 & 0.93 & 1.70 & 507.1 & $-79.0$ & $-6.0$ \\
13 & 0.60 & $-0.40$ & 245.7 & $+30.3$ & $+23.6$ \\
\midrule
\multicolumn{4}{@{}l}{Root mean square} & 30.2 & 23.6 \\
\bottomrule
\end{tabular}
\end{table}

\section{Conclusions}\label{sec:conclusions}

This study presents a thermal-hydraulics solver for steady-state and
transient analysis of pebble-bed high-temperature gas-cooled reactor (HTGR)
cores. It combines a two-dimensional axisymmetric porous-medium formulation
with separate solid and helium energy equations, accounting for thermal
non-equilibrium, interphase heat transfer, radial dispersion, and
temperature-dependent material properties. A reduced-order eigenfunction
representation of heat conduction within individual fuel pebbles enables the
prediction of fuel, moderator, and pebble-centre temperatures during transient
operation. Heat transfer is included through graphite reflectors, coolant
riser channels, and the surrounding reactor structures.

The solver was evaluated against three established benchmarks: SANA-1,
HTR-MODUL-200, and HTR-10. For SANA-1, the predicted temperatures yielded
root-mean-square (RMS) errors of \SI{23.7}{K} and \SI{36.9}{K} at \SI{30}{kW}
and \SI{10}{kW}, respectively. For HTR-MODUL-200, the predicted solid
temperature distribution agreed with the HTR Code Package within \SI{8.3}{K}
RMS, demonstrating good consistency. For HTR-10, comparison with experimental
measurements reports an RMS error of \SI{30.2}{K}, compared with
\SI{23.6}{K} for PANTHERMIX, although PANTHERMIX computed its own power
distribution, while this model imposed the one supplied with the benchmark. These three comparisons have demonstrated the
capability of the proposed framework to reproduce the principal thermal
characteristics of pebble-bed reactor cores using established heat-transfer
correlations without introducing fitted parameters.

An important contribution of this work is the development of a modular
computational framework that can generate spatially and temporally resolved
thermal-hydraulic data under prescribed changes in reactor power, helium flow
rate, and inlet temperature. Taking a given set of power distributions and
returning fuel and moderator temperature fields, the solver provides a
practical interface for coupling with neutronics calculations. This capability
establishes a foundation for future multiphysics simulations and the
generation of transient datasets for reduced-order modelling,
machine-learning surrogates, and nuclear digital-twin applications.

The present model is primarily intended for normal operating conditions
dominated by forced convection, with the following limitations that can be
resolved in future work: the absence of natural-circulation flow reversal
during pressurised loss-of-forced-cooling events, the assumption of uniform
pebble-bed porosity, and the simplified representation of flow within the
upper and lower plenums. While the steady-state predictions have been
evaluated against experimental measurements and established computational
benchmarks, additional reactor-level transient validation and systematic
uncertainty quantification are needed to establish predictive reliability over
a broader operating range. Future work will focus on extending the
thermal-hydraulic formulation to buoyancy-dominated conditions, improving
near-wall and plenum representations, and coupling the solver with a
neutronics module to capture feedback between reactor power and temperature
distributions. The resulting integrated framework is expected to support
computationally efficient reactor dynamics studies and the development of
physics-informed surrogate models for advanced reactor monitoring and
digital-twin applications.

\section*{Data availability}
The source code of the module is proprietary and is not publicly available.
The equations and closures used in this work, and the principal input values,
are given in the paper and its supplementary material. The power distribution
imposed on the HTR-MODUL-200 is that of the HCP model of the plant, which is
not publicly available.

\section*{CRediT authorship contribution statement}
\textbf{Seow Chun Yong:} Conceptualization, Methodology, Software, Validation,
Formal analysis, Investigation, Data curation, Visualization,
Writing -- original draft,
Writing -- review and editing.
\textbf{Tan Zhe Chuan:}
Writing -- review and editing.
\textbf{Xiao Sicong:} Resources,
Writing -- review and editing.
\textbf{Ricky Ang:} Supervision, Project administration,
Writing -- review and editing.

\section*{Funding}
This research did not receive any specific grant from funding agencies in the
public, commercial, or not-for-profit sectors.

\section*{Declaration of competing interest}
The authors declare that they have no known competing financial interests or
personal relationships that could have appeared to influence the work reported
in this paper.

\section*{Declaration of generative AI and AI-assisted technologies in the
manuscript preparation process}
During the preparation of this work the authors used Claude (Anthropic),
through Claude Code, to draft and edit the text of the manuscript, to write,
review and test the source code of the module and the scripts that produce its results and
figures, to manage literature sources, and to perform comparisons between
results and benchmarks. After using this tool, the authors reviewed and edited
the content as needed and take full responsibility for the content of the
published article.


\begin{thebibliography}{10}
\expandafter\ifx\csname url\endcsname\relax
  \def\url#1{\texttt{#1}}\fi
\expandafter\ifx\csname urlprefix\endcsname\relax\def\urlprefix{URL }\fi
\expandafter\ifx\csname href\endcsname\relax
  \def\href#1#2{#2} \def\path#1{#1}\fi

\bibitem{kochunas2021dtuq}
B.~Kochunas, X.~Huan, {Digital Twin Concepts with Uncertainty for Nuclear Power
  Applications}, Energies 14~(14) (2021) 4235.
\newblock \href {https://doi.org/10.3390/en14144235}
  {\path{doi:10.3390/en14144235}}.

\bibitem{doe2020gemina}
{U.S. Department of Energy}, {DOE Announces \$27 Million for Advanced Nuclear
  Reactor Systems Operational Technology}, ARPA-E GEMINA program announcement,
  13 May 2020,
  \url{https://www.energy.gov/articles/doe-announces-27-million-advanced-nuclear-reactor-systems-operational-technology}
  (2020).

\bibitem{lim2026genivdt}
J.~Y. Lim, D.~Pylorof, H.~E. Garcia, K.~Duraisamy, {A digital twin framework
  for generation-IV reactors with reinforcement learning-enabled health-aware
  supervisory control}, Progress in Nuclear Energy 192 (2026) 106105.
\newblock \href {https://doi.org/10.1016/j.pnucene.2025.106105}
  {\path{doi:10.1016/j.pnucene.2025.106105}}.

\bibitem{yadav2021dtgaps}
V.~Yadav, V.~Agarwal, A.~V. Gribok, R.~D. Hays, A.~J. Pluth, C.~S. Ritter,
  H.~Zhang, P.~K. Jain, P.~Ramuhalli, D.~Eskins, J.~Carlson, R.~L. Gascot,
  C.~Ulmer, R.~Iyengar, {Technical Challenges and Gaps in Digital-Twin-Enabling
  Technologies for Nuclear Reactor Applications}, Tech. Rep.
  TLR/RES-DE-REB-2021-17, U.S. Nuclear Regulatory Commission, Office of Nuclear
  Regulatory Research, {ADAMS} ML21361A261,
  \url{https://www.nrc.gov/docs/ML2136/ML21361A261.pdf} (2021).

\bibitem{gong2022digitaltwin}
H.~Gong, S.~Cheng, Z.~Chen, Q.~Li, {Data-Enabled Physics-Informed Machine
  Learning for Reduced-Order Modeling Digital Twin: Application to Nuclear
  Reactor Physics}, Nuclear Science and Engineering 196~(6) (2022) 668--693.
\newblock \href {https://doi.org/10.1080/00295639.2021.2014752}
  {\path{doi:10.1080/00295639.2021.2014752}}.

\bibitem{kobayashi2024deeponet}
K.~Kobayashi, S.~B. Alam, {Deep neural operator-driven real-time inference to
  enable digital twin solutions for nuclear energy systems}, Scientific Reports
  14~(1) (2024) 2101.
\newblock \href {https://doi.org/10.1038/s41598-024-51984-x}
  {\path{doi:10.1038/s41598-024-51984-x}}.

\bibitem{lim2025fhr}
J.~Y. Lim, J.~Li, D.~O'Grady, T.~Downar, K.~Duraisamy, {A hybrid surrogate
  modeling framework for the Digital Twin of a Fluoride-salt-cooled
  High-temperature Reactor (FHR)}, Nuclear Engineering and Design 433 (2025)
  113690.
\newblock \href {https://doi.org/10.1016/j.nucengdes.2024.113690}
  {\path{doi:10.1016/j.nucengdes.2024.113690}}.

\bibitem{almukhametov2026gnode}
A.~Almukhametov, D.~Lim, R.~Hu, Y.~Liu, {Graph Neural ODE Digital Twins for
  Control-Oriented Reactor Thermal-Hydraulic Forecasting Under Partial
  Observability}, IEEE Transactions on Nuclear Science 73~(10) (2026)
  3837--3855.
\newblock \href {https://doi.org/10.1109/TNS.2026.3732134}
  {\path{doi:10.1109/TNS.2026.3732134}}.

\bibitem{che2022fuelperf}
Y.~Che, J.~Yurko, P.~Seurin, K.~Shirvan, {Machine learning-assisted surrogate
  construction for full-core fuel performance analysis}, Annals of Nuclear
  Energy 168 (2022) 108905.
\newblock \href {https://doi.org/10.1016/j.anucene.2021.108905}
  {\path{doi:10.1016/j.anucene.2021.108905}}.

\bibitem{prince2024pebble}
Z.~M. Prince, P.~Balestra, J.~Ortensi, S.~Schunert, O.~Calvin, J.~T. Hanophy,
  K.~Mo, G.~Strydom, {Sensitivity analysis, surrogate modeling, and
  optimization of pebble-bed reactors considering normal and accident
  conditions}, Nuclear Engineering and Design 428 (2024) 113466.
\newblock \href {https://doi.org/10.1016/j.nucengdes.2024.113466}
  {\path{doi:10.1016/j.nucengdes.2024.113466}}.

\bibitem{riva2026ctf4nuclear}
S.~Riva, C.~Introini, A.~Cammi, et~al., {CTF4Nuclear: Common Task Framework for
  Nuclear Fission and Fusion Models}, arXiv preprint arXiv:2605.15549 (2026).
\newblock \href {https://doi.org/10.48550/arXiv.2605.15549}
  {\path{doi:10.48550/arXiv.2605.15549}}.

\bibitem{jiang2026htrpmccs}
D.~Jiang, Z.~Dong, Y.~Zhu, H.~Yu, X.~Huang, {Coordinated control of the World's
  first multi-modular high temperature gas-cooled reactor power plant HTR-PM},
  Nuclear Engineering and Technology 58~(1) (2026) 103940.
\newblock \href {https://doi.org/10.1016/j.net.2025.103940}
  {\path{doi:10.1016/j.net.2025.103940}}.

\bibitem{zhang2024htrpmloc}
Z.~Zhang, Y.~Dong, F.~Li, X.~Huang, Y.~Zheng, Z.~Dong, H.~Zhang, Z.~Chen,
  X.~Li, {Loss-of-cooling tests to verify inherent safety feature in the
  world's first HTR-PM nuclear power plant}, Joule 8~(7) (2024) 2146--2159.
\newblock \href {https://doi.org/10.1016/j.joule.2024.06.014}
  {\path{doi:10.1016/j.joule.2024.06.014}}.

\bibitem{zhang2024hcp}
J.~Zhang, C.~Liu, J.~Li, R.~Maci\'an-Juan, {A Status Update and the Development
  Progress of the HTR Code Package}, International Journal of Energy Research
  2024~(1) (2024) 8885115.
\newblock \href {https://doi.org/10.1155/2024/8885115}
  {\path{doi:10.1155/2024/8885115}}.

\bibitem{kasselmann2014hcp}
S.~Kasselmann, C.~Druska, S.~Herber, S.~J\"uhe, F.~Keller, D.~Lambertz, J.~Li,
  S.~Scholthaus, D.~Shi, A.~Xhonneux, H.-J. Allelein, {Status of the
  development of a fully integrated code system for the simulation of high
  temperature reactor cores}, Nuclear Engineering and Design 271 (2014)
  341--347.
\newblock \href {https://doi.org/10.1016/j.nucengdes.2013.11.059}
  {\path{doi:10.1016/j.nucengdes.2013.11.059}}.

\bibitem{kasselmann2018hcp}
S.~Kasselmann, A.~Xhonneux, F.~Tantillo, A.~Trabadela, D.~Lambertz, H.-J.
  Allelein, {Verification of the HTR code package (HCP) as a comprehensive HTR
  steady state and transient safety analysis framework}, Nuclear Engineering
  and Design 329 (2018) 167--176.
\newblock \href {https://doi.org/10.1016/j.nucengdes.2017.11.044}
  {\path{doi:10.1016/j.nucengdes.2017.11.044}}.

\bibitem{zhang2026dayu3d}
H.-J. Zhang, Y.-T. Wen, D.~She, Y.-H. Zheng, L.~Shi, {DAYU3D: a modern code for
  HTGR thermal-hydraulic design and accident analysis}, Nuclear Science and
  Techniques 37~(5) (2026) 75.
\newblock \href {https://doi.org/10.1007/s41365-026-01889-3}
  {\path{doi:10.1007/s41365-026-01889-3}}.

\bibitem{gerwin1989tinte}
H.~Gerwin, W.~Scherer, E.~Teuchert, {The TINTE Modular Code System for
  Computational Simulation of Transient Processes in the Primary Circuit of a
  Pebble-Bed High-Temperature Gas-Cooled Reactor}, Nuclear Science and
  Engineering 103~(3) (1989) 302--312.
\newblock \href {https://doi.org/10.13182/nse89-a23682}
  {\path{doi:10.13182/nse89-a23682}}.

\bibitem{shi2015mgt3d}
D.~Shi, {Extension of the Reactor Dynamics Code MGT-3D for Pebblebed and
  Blocktype High-Temperature-Reactors}, Ph.D. thesis, RWTH Aachen University,
  {S}chriften des Forschungszentrums J\"ulich, Reihe Energie \& Umwelt, Band
  257, ISBN 978-3-95806-045-6 (2015).

\bibitem{druska2012tintemgt}
C.~Druska, K.~N\"unighoff, S.~Kasselmann, H.-J. Allelein, {Code-to-code
  comparison between TINTE and MGT for steady state scenario}, Nuclear
  Engineering and Design 251 (2012) 111--116.
\newblock \href {https://doi.org/10.1016/j.nucengdes.2011.10.064}
  {\path{doi:10.1016/j.nucengdes.2011.10.064}}.

\bibitem{ding2009daltonavr}
M.~Ding, B.~Boer, J.~Kloosterman, D.~Lathouwers, {Evaluation of experiments in
  the AVR with the DALTON--THERMIX coupled code system}, Nuclear Engineering
  and Design 239~(12) (2009) 3105--3115.
\newblock \href {https://doi.org/10.1016/j.nucengdes.2009.09.028}
  {\path{doi:10.1016/j.nucengdes.2009.09.028}}.

\bibitem{boer2010daltonthermix}
B.~Boer, D.~Lathouwers, J.~L. Kloosterman, T.~H. J.~J. Van Der~Hagen,
  G.~Strydom, {Validation of the DALTON-THERMIX Code System with Transient
  Analyses of the HTR-10 and Application to the PBMR}, Nuclear Technology
  170~(2) (2010) 306--321.
\newblock \href {https://doi.org/10.13182/nt10-a9485}
  {\path{doi:10.13182/nt10-a9485}}.

\bibitem{seubert2012tortattica}
A.~Seubert, A.~Sureda, J.~Bader, J.~Lapins, M.~Buck, E.~Laurien, {The 3-D
  time-dependent transport code TORT-TD and its coupling with the 3D
  thermal-hydraulic code ATTICA3D for HTGR applications}, Nuclear Engineering
  and Design 251 (2012) 173--180.
\newblock \href {https://doi.org/10.1016/j.nucengdes.2011.09.067}
  {\path{doi:10.1016/j.nucengdes.2011.09.067}}.

\bibitem{zhang2025dayu}
H.~Zhang, B.~Tan, D.~She, L.~Shi, {An efficient method for solving flow field
  in high temperature gas-cooled reactor}, Progress in Nuclear Energy 180
  (2025) 105599.
\newblock \href {https://doi.org/10.1016/j.pnucene.2024.105599}
  {\path{doi:10.1016/j.pnucene.2024.105599}}.

\bibitem{xu2026necppandath}
D.~Xu, Y.~Wang, Y.~Wu, A.~Zhang, L.~Cao, H.~Wu, Y.~Luo, {Development and
  verification of thermal hydraulic model of the pebble bed high-temperature
  gas-cooled reactor core analysis code NECP-Panda}, Annals of Nuclear Energy
  226 (2026) 111810.
\newblock \href {https://doi.org/10.1016/j.anucene.2025.111810}
  {\path{doi:10.1016/j.anucene.2025.111810}}.

\bibitem{novak2019pronghorn}
A.~Novak, J.~Peterson, L.~Zou, D.~Andr\v{s}, R.~Slaybaugh, R.~Martineau,
  {Validation of Pronghorn friction-dominated porous media thermal-hydraulics
  model with the SANA experiments}, Nuclear Engineering and Design 350 (2019)
  182--194.
\newblock \href {https://doi.org/10.1016/j.nucengdes.2019.04.037}
  {\path{doi:10.1016/j.nucengdes.2019.04.037}}.

\bibitem{novak2021pronghorn}
A.~J. Novak, R.~W. Carlsen, S.~Schunert, P.~Balestra, D.~Reger, R.~N.
  Slaybaugh, R.~C. Martineau, {Pronghorn: A Multidimensional Coarse-Mesh
  Application for Advanced Reactor Thermal Hydraulics}, Nuclear Technology
  207~(7) (2021) 1015--1046.
\newblock \href {https://doi.org/10.1080/00295450.2020.1825307}
  {\path{doi:10.1080/00295450.2020.1825307}}.

\bibitem{iaea2000sana}
{International Atomic Energy Agency},
  \href{https://inis.iaea.org/records/f0npv-nh336}{{Heat Transport and
  Afterheat Removal for Gas Cooled Reactors Under Accident Conditions}}, Tech.
  Rep. IAEA-TECDOC-1163, International Atomic Energy Agency, Vienna (2000).
\newline\urlprefix\url{https://inis.iaea.org/records/f0npv-nh336}

\bibitem{butland1973graphitecp}
A.~Butland, R.~Maddison, {The specific heat of graphite: An evaluation of
  measurements}, Journal of Nuclear Materials 49~(1) (1973) 45--56.
\newblock \href {https://doi.org/10.1016/0022-3115(73)90060-3}
  {\path{doi:10.1016/0022-3115(73)90060-3}}.

\bibitem{iaea2013tecdoc1694}
{International Atomic Energy Agency},
  \href{https://www-pub.iaea.org/MTCD/Publications/PDF/TE-1694_web.pdf}{{Evaluation
  of High Temperature Gas Cooled Reactor Performance: Benchmark Analysis
  Related to the PBMR-400, PBMM, GT-MHR, HTR-10 and the ASTRA Critical
  Facility}}, Tech. Rep. IAEA-TECDOC-1694, International Atomic Energy Agency,
  Vienna (2013).
\newline\urlprefix\url{https://www-pub.iaea.org/MTCD/Publications/PDF/TE-1694_web.pdf}

\bibitem{kta3102p1}
{Nuclear Safety Standards Commission (KTA)}, {Reactor Core Design for
  High-Temperature Gas-Cooled Reactors, Part 1: Calculation of the Material
  Properties of Helium}, Tech. Rep. Safety Standard KTA 3102.1, Nuclear Safety
  Standards Commission (KTA) (June 1978).

\bibitem{chan1973packed}
C.~K. Chan, C.~L. Tien, {Conductance of Packed Spheres in Vacuum}, Journal of
  Heat Transfer 95~(3) (1973) 302--308.
\newblock \href {https://doi.org/10.1115/1.3450056}
  {\path{doi:10.1115/1.3450056}}.

\bibitem{zehner1970}
P.~Zehner, E.~U. Schl\"under, {W\"armeleitf\"ahigkeit von Sch\"uttungen bei
  m\"a\ss igen Temperaturen}, Chemie Ingenieur Technik 42~(14) (1970) 933--941.
\newblock \href {https://doi.org/10.1002/cite.330421408}
  {\path{doi:10.1002/cite.330421408}}.

\bibitem{breitbach1980radiant}
G.~Breitbach, H.~Barthels, {The Radiant Heat Transfer in the High Temperature
  Reactor Core after Failure of the Afterheat Removal Systems}, Nuclear
  Technology 49~(3) (1980) 392--399.
\newblock \href {https://doi.org/10.13182/NT80-A17687}
  {\path{doi:10.13182/NT80-A17687}}.

\bibitem{banaschek1983jul1841}
J.~Banaschek, {Berechnungsmethoden und Analysen zum dynamischen Verhalten von
  Kraftwerksanlagen mit Hochtemperaturreaktor}, Dissertation,
  Rheinisch-Westf{\"a}lische Technische Hochschule Aachen, {P}ublished as
  report J{\"u}l-1841, Kernforschungsanlage J{\"u}lich GmbH. In German.
  \url{https://inis.iaea.org/records/qkhk5-yfc42} (1983).

\bibitem{petersen1983jul1872}
K.~Petersen, {Zur Sicherheitskonzeption des Hochtemperaturreaktors mit
  nat{\"u}rlicher W{\"a}rmeableitung aus dem Kern im St{\"o}rfall},
  Dissertation, Rheinisch-Westf{\"a}lische Technische Hochschule Aachen,
  {P}ublished as report J{\"u}l-1872, Kernforschungsanlage J{\"u}lich GmbH. In
  German. \url{https://inis.iaea.org/records/z08qm-ktz48} (1983).

\bibitem{reger2024nearwall}
D.~Reger, E.~Merzari, P.~Balestra, Y.~Hassan, {Improving the modeling of
  near-wall interphase heat transfer in porous media models of Pebble Bed
  Reactors}, Nuclear Engineering and Design 427 (2024) 113424.
\newblock \href {https://doi.org/10.1016/j.nucengdes.2024.113424}
  {\path{doi:10.1016/j.nucengdes.2024.113424}}.

\bibitem{kta3102p3}
{Nuclear Safety Standards Commission (KTA)}, {Reactor Core Design of
  High-Temperature Gas-Cooled Reactors, Part 3: Loss of Pressure through
  Friction in Pebble Bed Cores}, Tech. Rep. Safety Standard KTA 3102.3, Nuclear
  Safety Standards Commission (KTA) (March 1981).

\bibitem{stroh1979pebble}
K.~R. Stroh, {Thermal-Hydraulic Analysis Techniques for Axisymmetric Pebble Bed
  Nuclear Reactor Cores}, Tech. Rep. LA-7709-T, Los Alamos Scientific
  Laboratory, {P}hD thesis, Colorado State University (1979).
\newblock \href {https://doi.org/10.2172/6169433} {\path{doi:10.2172/6169433}}.

\bibitem{gerwin2010tinte}
H.~Gerwin, W.~Scherer, A.~Lauer, G.~Strydom,
  \href{https://juser.fz-juelich.de/record/820939}{{TINTE} -- a two-dimensional
  code for reactor dynamics}, Berichte des Forschungszentrums J{\"u}lich
  J{\"u}l-4294, Forschungszentrum J{\"u}lich GmbH, Institute for Energy
  Research (IEF-6), {I}SSN 0944-2952 (2009).
\newline\urlprefix\url{https://juser.fz-juelich.de/record/820939}

\bibitem{trabadela2020hcp}
A.~Trabadela~Ram\'irez, {High-Temperature Reactor Code Package Thermo-Fluid
  Dynamics Development}, Ph.D. thesis, RWTH Aachen University (2020).
\newblock \href {https://doi.org/10.18154/RWTH-2020-11969}
  {\path{doi:10.18154/RWTH-2020-11969}}.

\bibitem{nea2013pbmr400}
{OECD Nuclear Energy Agency},
  \href{https://www.oecd-nea.org/jcms/pl_19318}{{PBMR Coupled
  Neutronics/Thermal-hydraulics Transient Benchmark: The PBMR-400 Core Design.
  Volume 1, The Benchmark Definition}}, Tech. Rep. NEA/NSC/DOC(2013)10, OECD
  Nuclear Energy Agency, Nuclear Science Committee, Paris (July 2013).
\newline\urlprefix\url{https://www.oecd-nea.org/jcms/pl_19318}

\bibitem{auwerda2011nureth}
G.~J. Auwerda, Y.~H. Zheng, D.~Lathouwers, J.~L. Kloosterman, {Effect of
  Non-Uniform Porosity Distribution on Thermalhydraulics in a Pebble Bed
  Reactor}, in: Proceedings of the 14th International Topical Meeting on
  Nuclear Reactor Thermalhydraulics (NURETH-14), Toronto, Canada, 2011.
\newblock \href {https://doi.org/10.83144/pcns.v14i1.4424}
  {\path{doi:10.83144/pcns.v14i1.4424}}.

\bibitem{auwerda2014thesis}
G.~J. Auwerda, {Core Physics of Pebble Bed High Temperature Nuclear Reactors},
  Ph.D. thesis, Delft University of Technology, {I}SBN 978-94-6295-047-4
  (2014).
\newblock \href
  {https://doi.org/10.4233/uuid:58e75623-df33-45ef-8287-5b30d6b06c11}
  {\path{doi:10.4233/uuid:58e75623-df33-45ef-8287-5b30d6b06c11}}.

\bibitem{dittus1985}
F.~W. Dittus, L.~M.~K. Boelter, Heat transfer in automobile radiators of the
  tubular type, International Communications in Heat and Mass Transfer 12~(1)
  (1985) 3--22.
\newblock \href {https://doi.org/10.1016/0735-1933(85)90003-X}
  {\path{doi:10.1016/0735-1933(85)90003-X}}.

\bibitem{kta3102p2}
{Nuclear Safety Standards Commission (KTA)},
  \href{https://www.kta-gs.de/e/standards/3100/3102_2_engl_1983_06.pdf}{{Reactor
  Core Design of High-Temperature Gas-Cooled Reactors, Part 2: Heat Transfer in
  Spherical Fuel Elements}}, Tech. Rep. Safety Standard KTA 3102.2, Nuclear
  Safety Standards Commission (KTA) (1983).
\newline\urlprefix\url{https://www.kta-gs.de/e/standards/3100/3102_2_engl_1983_06.pdf}

\bibitem{bende2000pebble}
E.~E. Bende, Plutonium burning in a pebble-bed type high temperature nuclear
  reactor, Ph.D. thesis, Delft University of Technology,
  \url{http://resolver.tudelft.nl/uuid:31005933-088a-4766-b065-c648b873f4b1}
  (2000).

\bibitem{kugeler2019htr}
K.~Kugeler, Z.~Zhang, {Modular High-temperature Gas-cooled Reactor Power
  Plant}, Springer Berlin Heidelberg, 2019.
\newblock \href {https://doi.org/10.1007/978-3-662-57712-7}
  {\path{doi:10.1007/978-3-662-57712-7}}.

\bibitem{garciaberrocal2015triso}
A.~Garc{\'i}a-Berrocal, C.~Montalvo, J.~Bl{\'a}zquez, Temperature transients in
  {TRISO} type fuel, Annals of Nuclear Energy 76 (2015) 172--176.
\newblock \href {https://doi.org/10.1016/j.anucene.2014.09.031}
  {\path{doi:10.1016/j.anucene.2014.09.031}}.

\bibitem{lohnert1990htrmodule}
G.~Lohnert, {Technical design features and essential safety-related properties
  of the HTR-module}, Nuclear Engineering and Design 121~(2) (1990) 259--275.
\newblock \href {https://doi.org/10.1016/0029-5493(90)90111-a}
  {\path{doi:10.1016/0029-5493(90)90111-a}}.

\bibitem{dong2025multimodular}
Z.~Dong, Z.~Zhang, Y.~Dong, L.~Shi, X.~Huang, Y.~Zhu, D.~Jiang, {Testing the
  feasibility of multi-modular design in an HTR-PM nuclear plant}, Nature
  Communications 16 (2025) 2778.
\newblock \href {https://doi.org/10.1038/s41467-025-58194-7}
  {\path{doi:10.1038/s41467-025-58194-7}}.

\bibitem{hcpmodelhtrmodul200}
{Forschungszentrum J{\"u}lich}, {HTR Code Package (HCP)}, input model of the
  {HTR-Modul-200}, HCP version 549, {N}ot publicly available.

\bibitem{strydom2013htr}
G.~Strydom, H.~D. Gougar, {Preliminary reactor physics assessment of the HTR
  module with 14\% enriched UCO fuel}, Nuclear Engineering and Design 256
  (2013) 304--321.
\newblock \href {https://doi.org/10.1016/j.nucengdes.2012.08.013}
  {\path{doi:10.1016/j.nucengdes.2012.08.013}}.

\bibitem{celik2008gci}
I.~B. Celik, U.~Ghia, P.~J. Roache, C.~J. Freitas, Procedure for estimation and
  reporting of uncertainty due to discretization in {CFD} applications, Journal
  of Fluids Engineering 130~(7) (2008) 078001.
\newblock \href {https://doi.org/10.1115/1.2960953}
  {\path{doi:10.1115/1.2960953}}.

\bibitem{asme2009vv20}
{American Society of Mechanical Engineers}, {Standard for Verification and
  Validation in Computational Fluid Dynamics and Heat Transfer}, Tech. Rep.
  ASME V\&V 20-2009, The American Society of Mechanical Engineers, New York,
  NY, {R}eaffirmed 2021, ASME V\&V 20-2009 (R2021) (2009).

\bibitem{iaea2003tecdoc1382}
{International Atomic Energy Agency}, Evaluation of high temperature gas cooled
  reactor performance: Benchmark analysis related to initial testing of the
  {HTTR} and {HTR-10}, Tech. Rep. IAEA-TECDOC-1382, IAEA, Vienna, {I}SBN
  92-0-116203-0 (2003).

\end{thebibliography}
\end{document}